\documentclass[
    aps,
    pre,
    twocolumn,
    superscriptaddress,
    longbibliography
]{revtex4-2}

\usepackage{epsfig,amssymb,amsmath,graphicx,subfigure}
\usepackage{tabularx}
\usepackage{float}
\usepackage{setspace}
\usepackage{color}
\usepackage{array} 
\newcommand{\PreserveBackslash}[1]{\let\temp=\\#1\let\\=\temp} \newcolumntype{C}[1]{>{\PreserveBackslash\centering}p{#1}} \newcolumntype{R}[1]{>{\PreserveBackslash\raggedleft}p{#1}} \newcolumntype{L}[1]{>{\PreserveBackslash\raggedright}p{#1}} 
\usepackage{dcolumn}
\usepackage{bm}
\usepackage{soul}
\usepackage{ulem}
\usepackage{hyperref}
\makeatletter
\newcommand{\sp@fallbacklabel}[2]{%
  \@ifundefined{r@supp:#1}{%
    \expandafter\def\csname r@supp:#1\endcsname{{#2}{}{}{}{}}%
  }{}%
}
\sp@fallbacklabel{sec:sm_model}{I}
\sp@fallbacklabel{sec:sm_methods}{II}
\sp@fallbacklabel{sec:sm_collective_state_classification}{III}
\sp@fallbacklabel{sec:sm_pde}{IV}
\sp@fallbacklabel{sec:sm_annulus_more_data}{V}
\sp@fallbacklabel{sec:sm_offset_density_circulation}{VI}
\sp@fallbacklabel{sec:sm_system_size_multiple_vortices}{VII}
\makeatother

\begin{document}

\preprint{APS/123-QED}
\title{Spontaneous chirality in cyclic active counterflow}

\author{Ye Zhang}
\affiliation{Key Laboratory of Artificial Micro- and Nano-structures of Ministry of Education and School of Physics, Wuhan University, Wuhan 430072, China}

\author{Meng Xiao}
\email[E-mail: ]{phxiao@whu.edu.cn}
\affiliation{Key Laboratory of Artificial Micro- and Nano-structures of Ministry of Education and School of Physics, Wuhan University, Wuhan 430072, China}
\affiliation{Wuhan Institute of Quantum Technology, Wuhan 430206, China}

\author{Duanduan Wan}
\email[E-mail: ]{ddwan@whu.edu.cn}
\affiliation{Key Laboratory of Artificial Micro- and Nano-structures of Ministry of Education and School of Physics, Wuhan University, Wuhan 430072, China}
\date{\today}

\begin{abstract}
Counterflowing active systems, widespread across social, biological, and synthetic settings, commonly self-organize into lanes.
Yet many transport processes are inherently cyclic: upon reaching a destination, agents remain in the system, retarget, and join the returning flow. Here we explore such cyclic active counterflow using active Brownian particles that switch targets between two destination regions. We find a density-dependent competition among noncirculating transport, jammed, and coherently circulating states. Despite achiral microscopic dynamics and mirror-symmetric geometry, a circulating state spontaneously selects either clockwise or counterclockwise motion, with the two directions occurring with approximately equal probability. We identify a fluctuation-amplification mechanism underlying this spontaneous symmetry breaking. Furthermore, we examine a mirror-symmetry-breaking offset between the target interfaces and find that it strongly biases the circulation toward one handedness. 
Our results suggest that cyclic transport can fundamentally alter the collective organization of active counterflow, giving rise to spontaneous macroscopic chiral circulation rather than the familiar lane-like organization, with its handedness further controllable geometrically.
\end{abstract}
\maketitle

\textit{Introduction.}
Counterflow is a fundamental setting of collective transport, in which self-driven agents moving toward different destinations share the same space. Such flows arise widely across social~\cite{Helbing_1995_Social,Murakami_2021_Mutual,Zhang_2012_Ordering,Moussaid_2011_Simple}, biological~\cite{Couzin_2003_Self-organized,Poissonnier_2019_Experimental}, and synthetic systems~\cite{Dzubiella_2002_Lane,Chakrabarti_2004_Reentrance,Reichhardt_2018_Laning}, from animal and pedestrian traffic to driven particle mixtures~\cite{Ikeda_2017_Lane,Klymko_2016_Microscopic,Vissers_2011_Band}, making them a natural arena for studying how competing transport demands organize collective motion~\cite{Bacik_2023_Lane}. A striking and widely observed form of organization is spontaneous lane formation~\cite{Helbing_1995_Social,Murakami_2021_Mutual,Bacik_2023_Lane}: oppositely moving agents segregate into parallel streams traveling in the same direction~\cite{Dzubiella_2002_Lane,Vissers_2011_Lane,Zhang_2012_Ordering,Klymko_2016_Microscopic}, thereby reducing mutual obstruction and sustaining directed transport. The recurrence of laning across systems with widely different microscopic interactions has made it a paradigmatic form of collective organization in counterflowing matter~\cite{Dzubiella_2002_Lane,Rex_2007_Lane,Bacik_2023_Lane}. Lane formation and stability are nevertheless sensitive to particle dynamics and collective conditions, including lateral diffusion~\cite{Klymko_2016_Microscopic}, activity~\cite{Reichhardt_2018_Laning}, particle chirality~\cite{Bodrova_2024_Lane}, density~\cite{Rex_2007_Lane,Reichhardt_2018_Velocity}, and finite-size effects~\cite{Ikeda_2017_Lane,Yu_2024_Competition}.

Many transport processes, however, are inherently cyclic: commuters travel between home and work~\cite{Costa_2023_Public}, foraging ants shuttle between nests and food sources~\cite{Dussutour_2005_Temporal,Czaczkes_2013_Ant}, intraflagellar transport trains cycle between the base and tip of cilia~\cite{Chien__Dynamics,Wingfield_2017_IFT}, and photoresponsive synthetic microswimmers can exhibit repeated back-and-forth motion in patterned light fields~\cite{Niese_2020_Apparent,Lozano_2016_Phototaxis}. In such systems, reaching a destination does not necessarily terminate motion; the same agent can redirect and join the returning current. Cyclic transport therefore couples the two opposing currents at the level of individual trajectories, as each agent repeatedly alternates between them.
This raises a basic question: can such cyclic coupling qualitatively alter the familiar laning organization of counterflow? Because active flows can also be strongly influenced by boundaries~\cite{Fily_2014_Dynamicsb,Solon_2015_Pressure,Patteson_2018_propagation} and confinement~\cite{Woodhouse_2012_Spontaneous,Wioland_2013_Confinement,Wioland_2016_Directed,Wioland_2016_Ferromagnetic,Souslov_2017_Topological,Nishiguchi_2018_Engineering,Beppu_2022_Exploring,Hardouin_2020_Active}, the geometry of the interfaces at which agents retarget may provide an additional route for controlling the resulting collective organization.

Here, we address these questions using active Brownian particles that repeatedly shuttle between two target regions and switch targets upon arrival. The boundaries separating the target regions from the intervening transport region define target interfaces, whose geometry determines where particles retarget and how their subsequent motion is directed. We find a density-dependent competition among noncirculating transport, jammed, and coherently circulating states. When circulation emerges, the system spontaneously selects either clockwise (CW) or counterclockwise (CCW) motion despite mirror-symmetric geometry and achiral microscopic dynamics. Using a reduced annular geometry, we identify a fluctuation-amplification mechanism by which microscopic directional imbalances are amplified into macroscopic circulation, thereby driving the spontaneous breaking of mirror symmetry. Introducing a mirror-symmetry-breaking offset between the target interfaces strongly biases the circulation toward one direction. Together, these results show that cyclic transport can fundamentally alter the collective organization of active counterflow, enabling spontaneous macroscopic chiral circulation whose handedness can be further controlled geometrically.

\begin{figure}[t]
    \centering
    \includegraphics[width=1\linewidth]{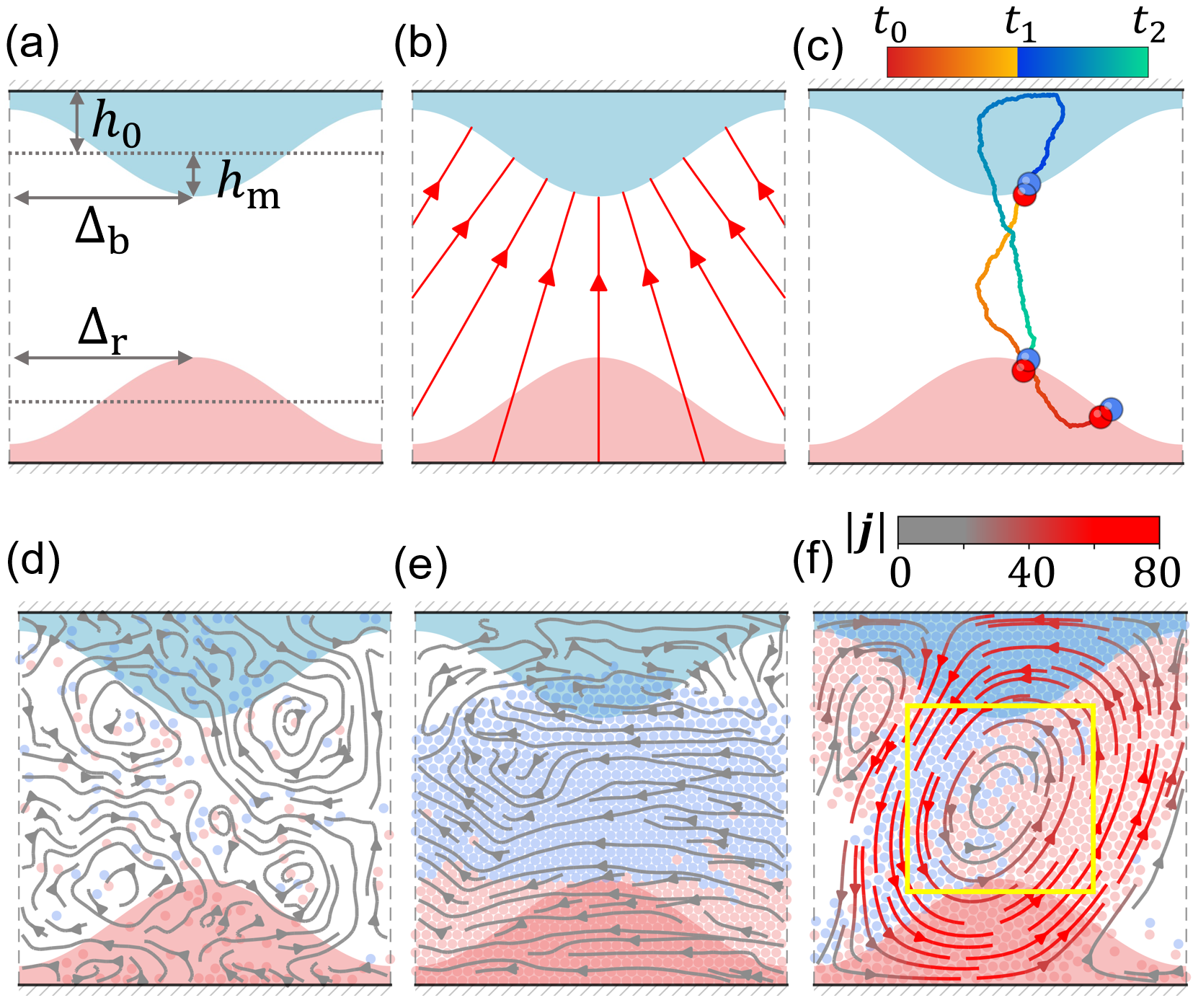}
\caption{
(a) Schematic of the system. The light-red and light-blue shaded regions denote two target regions bounded by sinusoidally modulated target interfaces. The system is confined by repulsive WCA walls at the upper and lower boundaries and is periodic along the horizontal direction.
(b) Field lines of the target-direction field $\beta_{\mathrm r}(\bm r)$ for particles targeting the light-blue region; red arrows indicate the local direction of the field outside the light-blue target region.
(c) Representative single-particle trajectory illustrating one cyclic-retargeting cycle, with the trajectory color indicating time. Marker switching occurs upon entry into the target regions at $t_0$, $t_1$, and $t_2$.
(d--f) Representative snapshots at $\rho=0.2$ in (d) and $\rho=1.30$ in (e,f). Panel (d) shows noncirculating transport, while (e) and (f) show a jammed state and a coherently circulating state, respectively. The overlaid streamlines represent the coarse-grained particle-current field $\bm j$, and the color bar above (f) indicates its magnitude for (d--f). The yellow box in (f) marks the selected region used to evaluate the circulation in Eq.~\eqref{eq:box_circulation}. 
}
\label{fig:model_overview}
\end{figure}

\textit{Model.}
We consider active Brownian particles in a two-dimensional channel, periodic along $x$ with period $L_x$ and confined by repulsive WCA walls separated by $L_y$ along $y$ [Fig.~\ref{fig:model_overview}(a)]. Two permeable, sinusoidally modulated interfaces separate the light-blue and light-red target regions from an intervening neutral transport region, representing the lowest-order periodic perturbation of flat interfaces. Their geometry is characterized by the mean target-region height $h_0$, modulation amplitude $h_{\mathrm m}$, and lateral shifts $\Delta_{\mathrm b}$ and $\Delta_{\mathrm r}$. We define the normalized relative interface offset
\begin{equation}
\widetilde{\Delta}_{\mathrm{br}}
=
\frac{2(\Delta_{\mathrm b}-\Delta_{\mathrm r})}{L_x}.
\label{eq:lateralshift}
\end{equation}
The configurations at $\widetilde{\Delta}_{\mathrm{br}}=0$ and $1$ are mirror symmetric, whereas intermediate offsets explicitly break this symmetry (see SM Sec.~\ref*{supp:sec:sm_model}).

For particle $i$, with position $\bm r_i$ and orientation $\theta_i$, the overdamped dynamics are~\cite{Zhang_2026_Programming,Zhang_2025_Self-propelled,Digregorio_2018_Full,Redner_2013_Structure}
\begin{align}
\dot{\bm r}_i
&=
\frac{1}{\gamma}
\left[
F_0\bm n(\theta_i)-\nabla_i U_i
\right]
+
\sqrt{2D_{\mathrm t}}\,\bm\eta_i^{\mathrm t},
\label{eq:paper_trans}
\\
\dot{\theta}_i
&=
J\sin\!\left[
\beta_{s_i}(\bm r_i)-\theta_i
\right]
+
\sqrt{2D_{\mathrm r}}\,\eta_i^{\mathrm r},
\label{eq:paper_rot}
\end{align}
where $\bm n(\theta_i)=(\cos\theta_i,\sin\theta_i)$, $F_0$ is the self-propulsion force, $D_{\mathrm t}$ and $D_{\mathrm r}$ are the translational and rotational diffusion coefficients, and $U_i$ accounts for purely repulsive WCA interactions between particles and with the confining walls. The noises are independent Gaussian white noises, and $J$ sets the reorientation rate toward the target-direction field $\beta_{s_i}(\bm r)$.

Each particle carries an internal marker $s_i\in\{\mathrm b,\mathrm r\}$ that determines its destination. Upon entering the light-blue (light-red) target region, it adopts marker $\mathrm b$ ($\mathrm r$) and subsequently targets the opposite region. The local target direction points from the particle toward the nearest point on the interface of its destination region, as illustrated in Fig.~\ref{fig:model_overview}(b); its general construction is given in SM Sec.~\ref*{supp:sec:sm_model}. Figure~\ref{fig:model_overview}(c) illustrates one complete retargeting cycle. At $t_0$, a particle with marker $\mathrm b$ enters the light-red target region, switches to marker $\mathrm r$, and retargets toward the light-blue region. Upon reaching the light-blue region at $t_1$, it switches back to marker $\mathrm b$ and retargets toward the light-red region, which it reaches again at $t_2$, completing the cycle. The target interfaces exert no force, and the model contains neither attractive interactions nor explicit interparticle alignment. Importantly, the microscopic rules contain no intrinsic chirality: in a mirror-symmetric geometry, CW- and CCW-like trajectories are symmetry-related, and neither handedness is preferred a priori.

We use reduced units with $\sigma=k_{\mathrm B}T=\gamma=1$. Using the Einstein relation $D_{\mathrm t}=k_{\mathrm B}T/\gamma$, this gives $D_{\mathrm t}=1$ and the Brownian time $\tau_{\mathrm B}=\sigma^2/D_{\mathrm t}=1$. Unless stated otherwise, we set $D_{\mathrm r}=3$, $F_0=100$, $J=10$, $L_x=L_y=30$, $h_0=5$, and $h_{\mathrm m}=3.5$. We first vary the particle density $\rho$ at $\widetilde{\Delta}_{\mathrm{br}}=0$ and subsequently examine the effects of the interface offset and other geometric parameters. Numerical details are provided in SM Sec.~\ref*{supp:sec:sm_methods}.

\textit{Results.}
We first examine how the collective behavior changes with particle density. At low density, e.g., $\rho=0.2$, interparticle collisions are infrequent, and particles move largely independently toward their instantaneous target regions [Fig.~\ref{fig:model_overview}(d) and Movie~S1]. Individual trajectories may be curved or loop-like, but their motion does not organize into a coherent circulation with a persistent handedness. The coarse-grained particle-current field, $\bm j(\bm r)=\rho(\bm r)\bm u(\bm r)$, therefore remains weak and exhibits no persistent large-scale circulation, as reflected by the predominantly gray streamlines in Fig.~\ref{fig:model_overview}(d). Details of the particle-current calculation are provided in SM Sec.~\ref*{supp:sec:sm_methods}.

At higher density, e.g., $\rho=1.30$, two qualitatively distinct states can occur under identical control parameters [Figs.~\ref{fig:model_overview}(e) and \ref{fig:model_overview}(f)]. In the jammed state [Fig.~\ref{fig:model_overview}(e) and Movie~S2], the two populations form spatially segregated dense domains, with blue particles occupying predominantly the upper and central parts of the channel and red particles concentrated toward the lower part. Because the two populations target opposite regions, their opposing motions become mutually obstructed in the crowded interior, strongly suppressing transport between the two target regions. The system consequently remains in a long-lived configuration with a weak particle-current field and no persistent macroscopic circulation. By contrast, in the circulating state [Fig.~\ref{fig:model_overview}(f) and Movie~S3], the two populations avoid sustained blockage and organize into a coherent closed flow with a vortex core located near the center of the channel. As indicated by the streamline colors in Fig.~\ref{fig:model_overview}(f), the particle current is strongest along the outer part of the circulating structure and weaker near its core, with most particles participating in the macroscopic circulation.  The occurrence of long-lived jammed and circulating states under identical control parameters indicates a dynamically multistable regime. These collective states can persist for long times, while transitions between them can also occur (see SM Sec.~\ref*{supp:sec:sm_collective_state_classification}).

To quantify the collective dynamics, we introduce two complementary observables. The particle-current circulation is defined as
\begin{equation}
\Gamma_{\rm box}
=
\int_{\mathcal B}
\left(\nabla\times\bm j\right)_z\,\mathrm dA,
\label{eq:box_circulation}
\end{equation}
where $\mathcal B$ is a rectangular region of size $L_x/2\times L_y/2$. Its vertical position is fixed at the channel midline, while its horizontal position is chosen to maximize $|\Gamma_{\rm box}|$ [see the yellow rectangle in Fig.~\ref{fig:model_overview}(f)]. As a complementary measure of cyclic transport, we define the transition rate $\mathcal R_{\rm tr}$ as the number of marker-switching events per particle per unit time. Details of the circulation and transition-rate measurements are given in SM Sec.~\ref*{supp:sec:sm_methods}.

\begin{figure}[t]
    \centering
    \includegraphics[width=1\linewidth]{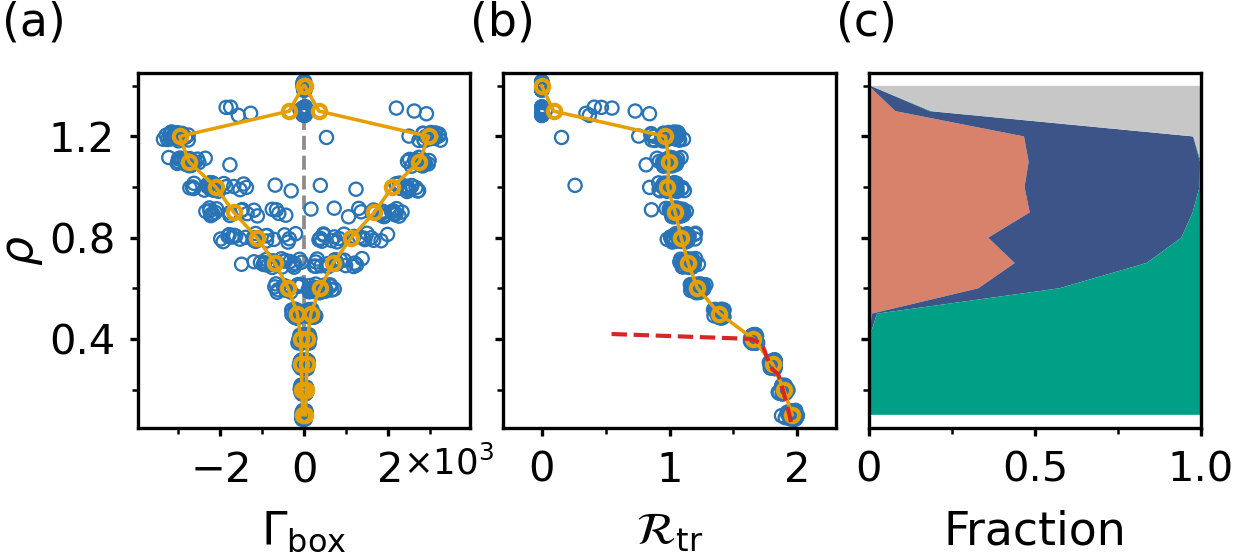}
\caption{
(a,b) Particle-current circulation $\Gamma_{\rm box}$ and per-particle transition rate $\mathcal R_{\rm tr}$ versus particle density $\rho$. Blue open circles denote individual realizations, and yellow connected circles show averages over independent realizations. In (a), the two yellow branches represent $\pm\langle|\Gamma_{\rm box}|\rangle$. The red dashed curve in (b) shows the prediction of the low-density continuum kinetic model (see SM Sec.~\ref*{supp:sec:sm_pde}).
(c) Fractions of noncirculating transport, CCW circulation, CW circulation, and jammed states, shown in teal, orange-red, blue, and gray, respectively. Details of sampling, averaging, and state classification are provided in SM Secs.~\ref*{supp:sec:sm_methods} and \ref*{supp:sec:sm_collective_state_classification}.
}
\label{fig:gamma-r_tr-fraction-fig2}
\end{figure}

Figure~\ref{fig:gamma-r_tr-fraction-fig2}(a) shows that $\Gamma_{\rm box}$ remains close to zero in the dilute regime. With increasing density, individual realizations develop either positive or negative $\Gamma_{\rm box}$, corresponding to spontaneous CCW and CW circulation, respectively. The characteristic circulation magnitude, summarized by the yellow branches $\pm\langle|\Gamma_{\rm box}|\rangle$, grows and reaches a maximum around $\rho\simeq1.2$. At still higher densities, an increasing number of realizations return toward $\Gamma_{\rm box}\simeq0$ as jammed states become increasingly prevalent.

The corresponding transition rate $\mathcal R_{\rm tr}$ is shown in Fig.~\ref{fig:gamma-r_tr-fraction-fig2}(b). To describe the dilute regime, we develop a low-density continuum kinetic model that retains target-directed reorientation and cyclic retargeting while incorporating the effect of crowding through a density-dependent effective propulsion speed (see SM Sec.~\ref*{supp:sec:sm_pde}). The model captures the decrease of $\mathcal R_{\rm tr}$ with increasing density in the dilute regime. Once coherent circulation develops, however, $\mathcal R_{\rm tr}$ departs from the continuum prediction and remains appreciable over a broad density range, indicating that circulation sustains cyclic transport despite increasing crowding. At the highest densities, jammed realizations exhibit a sharp suppression of $\mathcal R_{\rm tr}$ toward zero.

Figure~\ref{fig:gamma-r_tr-fraction-fig2}(c) summarizes this density-dependent behavior by showing the fractions of four states identified using $\Gamma_{\rm box}$ and $\mathcal R_{\rm tr}$: noncirculating transport (teal), CCW circulation (orange-red), CW circulation (blue), and jamming (gray). The classification criteria are given in SM Sec.~\ref*{supp:sec:sm_collective_state_classification}. At low density, noncirculating transport dominates, with $\Gamma_{\rm box}\simeq0$ and a finite transition rate. As $\rho$ increases, CW and CCW circulating states emerge with approximately equal probability and progressively replace the noncirculating state. At still higher density, the jammed fraction rises rapidly and eventually dominates, accompanied by the suppression of both $|\Gamma_{\rm box}|$ and $\mathcal R_{\rm tr}$.

\begin{figure}[!t]
    \centering
    \includegraphics[width=1\linewidth]{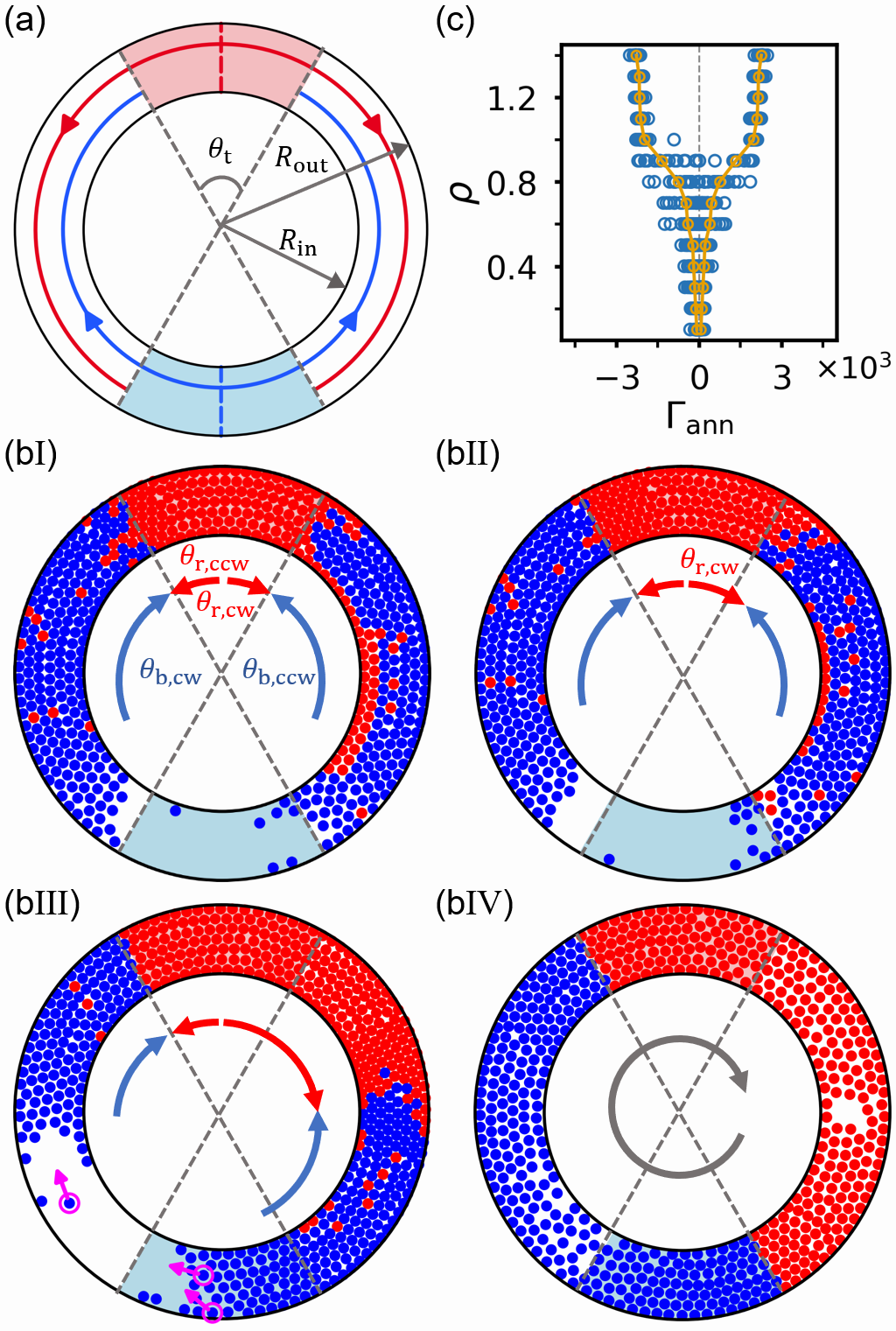}
\caption{
(a) Schematic of the annular geometry. The light-red and light-blue sectors denote the two target regions. The target-direction fields are restricted to the local tangential directions, as indicated by the colored arrows. The red and blue dashed lines mark the boundaries at which the preferred target direction switches between clockwise (CW) and counterclockwise (CCW).
(bI--bIV) Representative snapshots at $\rho=1.4$, illustrating the evolution from a temporarily jammed configuration in (bI) to a CW circulating state in (bIV) through the amplification of a directional imbalance. Particle colors indicate the internal markers. The red and blue curved arrows in (bI--bIII) indicate the directions and approximate angular extents of the corresponding particle populations; in (bI), these extents are denoted by $\theta_{s,\mathrm{CW/CCW}}$, with $s=\mathrm{r},\mathrm{b}$. The magenta circles in (bIII) highlight representative particles, and the magenta arrows indicate their instantaneous self-propulsion directions, $\bm n(\theta_i)$. The gray circular arrow in (bIV) indicates the resulting macroscopic CW circulation.
(c) Annular particle-current circulation $\Gamma_{\rm ann}$ as a function of particle density $\rho$. Blue open circles denote individual realizations, and the two yellow branches show $\pm\langle|\Gamma_{\rm ann}|\rangle$. Sampling and averaging details are given in SM Sec.~\ref*{supp:sec:sm_methods}. Throughout, $R_{\rm in}=10$, $R_{\rm out}=15$, and $\theta_{\rm t}=\pi/3$.
}
\label{fig:annulus_unidirectional}
\end{figure}

To isolate the mechanism underlying spontaneous circulation, we note that the circulating state in the channel is concentrated around the vortex core, with particle transport predominantly along the azimuthal direction. We therefore introduce an annular geometry that emphasizes this cyclic angular transport while reducing the influence of radial motion. As shown in Fig.~\ref{fig:annulus_unidirectional}(a), particles are confined between two concentric repulsive WCA walls of radii $R_{\rm in}$ and $R_{\rm out}$, and the target-direction field is restricted to the two local tangential directions, corresponding to clockwise (CW) and counterclockwise (CCW) motion. The light-red and light-blue sectors on opposite sides of the annulus define the two target regions, each with angular width $\theta_{\rm t}$. The colored arrows indicate the corresponding azimuthal target directions. The red and blue dashed lines mark the angular boundaries at which the preferred target direction switches between CW and CCW for particles targeting the opposite sector.

At low density, the annular system exhibits target-directed noncirculating transport consistent with that observed in the channel geometry, with no persistent global circulation (see SM Sec.~\ref*{supp:sec:sm_annulus_more_data}). Above a density threshold, however, the system spontaneously selects either CW or CCW circulation. Figure~\ref{fig:annulus_unidirectional}(b${\rm I}$--b${\rm IV}$) illustrates the symmetry-breaking process for a realization that ultimately develops CW circulation. Before circulation sets in [Fig.~\ref{fig:annulus_unidirectional}(b${\rm I}$)], the particles form a crowded, temporarily jammed configuration in which the CW- and CCW-moving populations are approximately balanced. Denoting the corresponding angular extents by $\theta_{\mathrm{r,CW}}$, $\theta_{\mathrm{b,CW}}$, $\theta_{\mathrm{r,CCW}}$, and $\theta_{\mathrm{b,CCW}}$, this configuration approximately satisfies
\[
\theta_{\mathrm{r,CW}}+\theta_{\mathrm{b,CW}}
\simeq
\theta_{\mathrm{r,CCW}}+\theta_{\mathrm{b,CCW}}.
\]

A fluctuation that slightly increases the CW-moving population breaks this balance, as indicated by the enlarged red CW arrow in Fig.~\ref{fig:annulus_unidirectional}(b${\rm II}$). Crowding then amplifies the imbalance. Some CCW-moving blue particles are displaced into the light-blue target region while still retaining their CCW orientation. After crossing the blue dashed line, however, the local target-direction field switches to favor CW motion. Their actual orientations relax toward this new preferred direction over a finite time, so that a subset of these particles has already reoriented CW and begins to join the CW-moving blue population, as indicated by the magenta arrows in Fig.~\ref{fig:annulus_unidirectional}(b${\rm III}$). This redirection further increases the CW-moving population and strengthens the directional imbalance, producing a positive-feedback loop that ultimately leads to macroscopic CW circulation [Fig.~\ref{fig:annulus_unidirectional}(b${\rm IV}$)]. By symmetry, an initial imbalance of the opposite sign leads to CCW circulation. The corresponding evolution is shown in Movie~S4.

For the annular geometry, we quantify the resulting symmetry breaking using the circulation $\Gamma_{\rm ann}$, obtained by integrating $(\nabla\times\bm j)_z$ over the annular circulation-analysis region rather than over the rectangular region $\mathcal B$ in Eq.~\eqref{eq:box_circulation} (see SM Sec.~\ref*{supp:sec:sm_methods}). As shown in Fig.~\ref{fig:annulus_unidirectional}(c), $\Gamma_{\rm ann}$ remains close to zero at low density. With increasing $\rho$, individual realizations develop either positive or negative $\Gamma_{\rm ann}$, corresponding to spontaneous CCW and CW circulation, respectively, analogous to the behavior observed in the channel geometry [Fig.~\ref{fig:gamma-r_tr-fraction-fig2}(a)]. The yellow branches $\pm\langle|\Gamma_{\rm ann}|\rangle$ summarize the characteristic circulation magnitude. The occurrence of both signs among independent realizations is consistent with the absence of an intrinsic preferred handedness. Variations of $R_{\rm in}$, $R_{\rm out}$, and $\theta_{\rm t}$ modify the quantitative density dependence of the circulation while preserving the qualitative emergence of spontaneous circulation (see SM Sec.~\ref*{supp:sec:sm_annulus_more_data}).

\begin{figure}[t]
    \centering
    \includegraphics[width=1\linewidth]{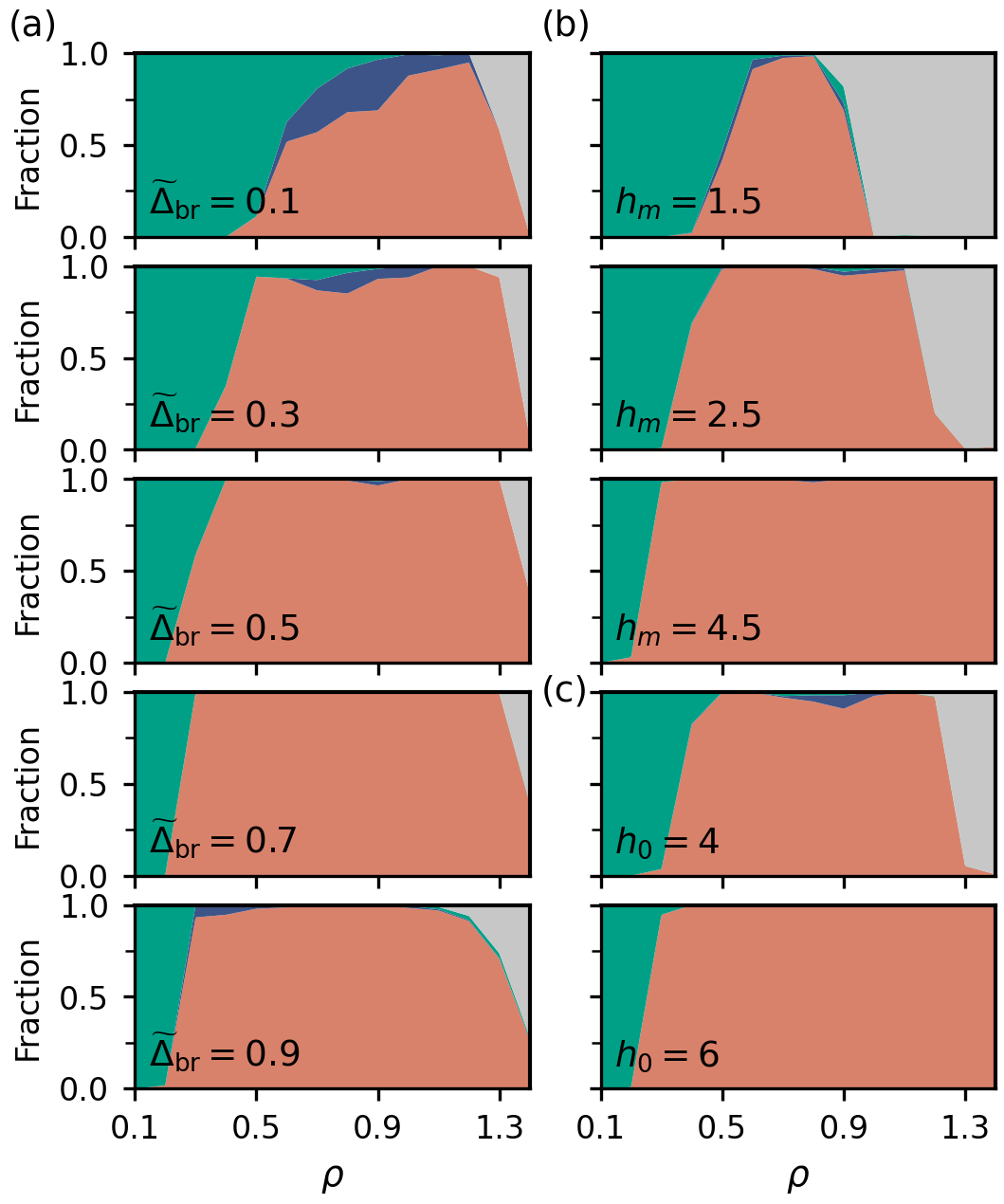}
\caption{
Density-dependent state fractions under variations of
(a) the relative interface offset $\widetilde{\Delta}_{\mathrm{br}}$,
(b) the modulation amplitude $h_{\mathrm m}$, and
(c) the mean target-region height $h_0$.
Colors are as in Fig.~\ref{fig:gamma-r_tr-fraction-fig2}(c).
In (a), $h_{\mathrm m}=3.5$ and $h_0=5$;
in (b), $\widetilde{\Delta}_{\mathrm{br}}=0.5$ and $h_0=5$;
and in (c), $\widetilde{\Delta}_{\mathrm{br}}=0.5$ and $h_{\mathrm m}=3.5$.
The varied parameter values are indicated in each panel, and all remaining parameters are as in Fig.~\ref{fig:gamma-r_tr-fraction-fig2}.
State classification and sampling are the same as in Fig.~\ref{fig:gamma-r_tr-fraction-fig2}(c) (see SM Secs.~\ref*{supp:sec:sm_methods} and \ref*{supp:sec:sm_collective_state_classification}).
}
\label{fig:geometry_dependence}
\end{figure}

We finally return to the channel geometry and examine how the relative interface offset controls the handedness of the circulating state. Figure~\ref{fig:geometry_dependence}(a) shows the density-dependent state fractions for $\widetilde{\Delta}_{\mathrm{br}}=0.1$--$0.9$. For the reference geometry $\widetilde{\Delta}_{\mathrm{br}}=0$ [Fig.~\ref{fig:gamma-r_tr-fraction-fig2}(c)], the two target interfaces share a common mirror axis, and CW and CCW circulation therefore occur with approximately equal probability. For intermediate offsets $0<\widetilde{\Delta}_{\mathrm{br}}<1$, this common reflection symmetry is broken, producing a pronounced bias toward CCW circulation; a low-density signature consistent with this directional bias is discussed in SM Sec.~\ref*{supp:sec:sm_offset_density_circulation}. At $\widetilde{\Delta}_{\mathrm{br}}=1$, the two interfaces again share a common mirror axis and the geometric bias vanishes.

Figures~\ref{fig:geometry_dependence}(b,c) further show how the competition between circulation and jamming is tuned by the interface geometry at fixed $\widetilde{\Delta}_{\mathrm{br}}=0.5$. In Fig.~\ref{fig:geometry_dependence}(b), reducing the modulation amplitude below the reference value $h_{\mathrm m}=3.5$ broadens the density range over which jamming occurs, whereas increasing $h_{\mathrm m}$ stabilizes CCW circulation over a wider range of densities. A similar trend is found for the mean target-region height in Fig.~\ref{fig:geometry_dependence}(c): reducing $h_0$ below the reference value $h_0=5$ enhances jamming, whereas increasing $h_0$ favors the circulating state. 
In both cases, increasing $h_{\mathrm m}$ or $h_0$ shifts the competition from jamming toward circulation.

\textit{Conclusion.}
In summary, we have shown that cyclic active counterflow can spontaneously develop macroscopic chiral circulation despite achiral microscopic dynamics and mirror-symmetric geometry. As the density increases, the system undergoes a competition among noncirculating transport, CW or CCW circulation, and jamming. Using the annular geometry, we identify a fluctuation-amplification mechanism underlying the spontaneous selection of circulation direction. We further show that breaking the geometric mirror symmetry through an interface offset strongly biases the selected handedness, while variations of the interface shape and target-region size tune the competition between circulation and jamming. In an enlarged channel, multiple vortices can coexist (see SM Sec.~\ref*{supp:sec:sm_system_size_multiple_vortices}), illustrating richer collective organization in larger systems. Taken together, our results show that cyclic transport can fundamentally alter the collective organization of active counterflow, allowing spontaneous macroscopic chiral circulation to emerge beyond the familiar lane-like organization, with its handedness further controllable geometrically.

\section*{ACKNOWLEDGMENTS}
This work was supported by the National Natural Science Foundation of China (Grant Nos. 12622502, 12274330, 12334015, and 12321161645) and the Young Top-Notch Talent Cultivation Program of Hubei Province. D.W. acknowledges support from the “Xiaomi Young Scholar Program” at Wuhan University.

\bibliographystyle{refs/apsrev4-2-titles}
\bibliography{refs/merge}

@article{Klymko_2016_Microscopic,
	title = {Microscopic origin and macroscopic implications of lane formation in mixtures of oppositely driven particles},
	volume = {94},
	url = {https://link.aps.org/doi/10.1103/PhysRevE.94.022608},
	doi = {10.1103/PhysRevE.94.022608},
	number = {2},
	journal = {Phys. Rev. E},
	author = {Klymko, Katherine and Geissler, Phillip L. and Whitelam, Stephen},
	month = aug,
	year = {2016},
	pages = {022608},
}

@article{Bacik_2023_Lane,
	title = {Lane nucleation in complex active flows},
	volume = {379},
	url = {https://www.science.org/doi/10.1126/science.add8091},
	doi = {10.1126/science.add8091},
	number = {6635},
	journal = {Science},
	author = {Bacik, Karol A. and Bacik, Bogdan S. and Rogers, Tim},
	month = mar,
	year = {2023},
	pages = {923--928},
}

@article{Bodrova_2024_Lane,
	title = {Lane formation in an active particle model with chirality for pedestrian traffic},
	volume = {643},
	url = {https://www.sciencedirect.com/science/article/pii/S0378437124003054},
	doi = {10.1016/j.physa.2024.129796},
	journal = {Physica A},
	author = {Bodrova, Anna S. and Najim, Fatema Al and Brilliantov, N. V.},
	month = jun,
	year = {2024},
	pages = {129796},
}

@article{Beppu_2022_Exploring,
	title = {Exploring order in active turbulence: geometric rule and pairing order transition in confined bacterial vortices},
	volume = {19},
	url = {https://pmc.ncbi.nlm.nih.gov/articles/PMC9173862/},
	doi = {10.2142/biophysico.bppb-v19.0020},
	journal = {Biophys. Physicobiol.},
	author = {Beppu, Kazusa and Maeda, Yusuke T.},
	month = may,
	year = {2022},
	pages = {e190020},
}

@article{Zhang_2012_Ordering,
	title = {Ordering in bidirectional pedestrian flows and its influence on the fundamental diagram},
	volume = {2012},
	url = {https://doi.org/10.1088/1742-5468/2012/02/P02002},
	doi = {10.1088/1742-5468/2012/02/P02002},
	number = {02},
	journal = {J. Stat. Mech.},
	author = {Zhang, J and Klingsch, W and Schadschneider, A and Seyfried, A},
	month = feb,
	year = {2012},
	pages = {P02002},
}

@article{Ikeda_2017_Lane,
	title = {Lane formation dynamics of oppositely self-driven binary particles: effects of density and finite system size},
	volume = {86},
	url = {https://doi.org/10.7566/JPSJ.86.044004},
	doi = {10.7566/JPSJ.86.044004},
	number = {4},
	journal = {J. Phys. Soc. Jpn.},
	author = {Ikeda, Kosuke and Kim, Kang},
	month = apr,
	year = {2017},
	pages = {044004},
}

@article{Reichhardt_2018_Laning,
	title = {Laning and clustering transitions in driven binary active matter systems},
	volume = {98},
	url = {https://link.aps.org/doi/10.1103/PhysRevE.98.022603},
	doi = {10.1103/PhysRevE.98.022603},
	number = {2},
	journal = {Phys. Rev. E},
	author = {Reichhardt, C. and Thibault, J. and Papanikolaou, S. and Reichhardt, C. J. O.},
	month = aug,
	year = {2018},
	pages = {022603},
}

@article{Couzin_2003_Self-organized,
	title = {Self-organized lane formation and optimized traffic flow in army ants},
	volume = {270},
	url = {https://doi.org/10.1098/rspb.2002.2210},
	doi = {10.1098/rspb.2002.2210},
	number = {1511},
	journal = {Proc. R. Soc. London, Ser. B},
	author = {Couzin, I. D. and Franks, N. R.},
	month = jan,
	year = {2003},
	pages = {139--146},
}

@article{Murakami_2021_Mutual,
	title = {Mutual anticipation can contribute to self-organization in human crowds},
	volume = {7},
	url = {https://www.science.org/doi/10.1126/sciadv.abe7758},
	doi = {10.1126/sciadv.abe7758},
	number = {12},
	journal = {Sci. Adv.},
	author = {Murakami, Hisashi and Feliciani, Claudio and Nishiyama, Yuta and Nishinari, Katsuhiro},
	month = mar,
	year = {2021},
	pages = {eabe7758},
}

@article{Digregorio_2018_Full,
title = {Full phase diagram of active {Brownian} disks: from melting to motility-induced phase separation},
shorttitle = {Full {{phase diagram}} of {{active brownian disks}}},
  author = {Digregorio, Pasquale and Levis, Demian and Suma, Antonio and Cugliandolo, Leticia F. and Gonnella, Giuseppe and Pagonabarraga, Ignacio},
  year = {2018},
  month = aug,
  journal = {Phys. Rev. Lett.},
  volume = {121},
  number = {9},
  pages = {098003},
  publisher = {{American Physical Society}},
  doi = {10.1103/PhysRevLett.121.098003},
  urldate = {2023-04-19}
}

@article{Redner_2013_Structure,
	title = {Structure and dynamics of a phase-separating active colloidal fluid},
	volume = {110},
	url = {https://link.aps.org/doi/10.1103/PhysRevLett.110.055701},
	doi = {10.1103/PhysRevLett.110.055701},
	journal = {Phys. Rev. Lett.},
	author = {Redner, Gabriel S. and Hagan, Michael F. and Baskaran, Aparna},
	month = {jan},
	year = {2013},
	pages = {055701},
}

@article{Woodhouse_2012_Spontaneous,
	title = {Spontaneous circulation of confined active suspensions},
	volume = {109},
	url = {https://link.aps.org/doi/10.1103/PhysRevLett.109.168105},
	doi = {10.1103/PhysRevLett.109.168105},
	journal = {Phys. Rev. Lett.},
	author = {Woodhouse, Francis G. and Goldstein, Raymond E.},
	month = {oct},
	year = {2012},
	pages = {168105},
}

@article{Solon_2015_Pressure,
	title = {Pressure is not a state function for generic active fluids},
	volume = {11},
	url = {https://www.nature.com/articles/nphys3377},
	doi = {10.1038/nphys3377},
	journal = {Nat. Phys.},
	author = {Solon, A. P. and Fily, Y. and Baskaran, A. and Cates, M. E. and Kafri, Y. and Kardar, M. and Tailleur, J.},
	month = {aug},
	year = {2015},
	pages = {673--678},
}

@article{Patteson_2018_propagation,
	title = {The propagation of active-passive interfaces in bacterial swarms},
	volume = {9},
	url = {https://doi.org/10.1038/s41467-018-07781-y},
	doi = {10.1038/s41467-018-07781-y},
	journal = {Nat. Commun.},
	author = {Patteson, Alison E. and Gopinath, Arvind and Arratia, Paulo E.},
	month = {dec},
	year = {2018},
	pages = {5373},
}

@article{Chakrabarti_2004_Reentrance,
  title = {Reentrance effect in the lane formation of driven colloids},
  author = {Chakrabarti, J. and Dzubiella, J. and L{\"o}wen, H.},
  year = 2004,
  month = jul,
  journal = {Phys. Rev. E},
  volume = {70},
  number = {1},
  pages = {012401},
  publisher = {American Physical Society},
  doi = {10.1103/PhysRevE.70.012401},
  urldate = {2026-08-11}
}

@article{Dzubiella_2002_Lane,
  title = {Lane formation in colloidal mixtures driven by an external field},
  author = {Dzubiella, J. and Hoffmann, G. P. and L{\"o}wen, H.},
  year = 2002,
  month = jan,
  journal = {Phys. Rev. E},
  volume = {65},
  number = {2},
  pages = {021402},
  publisher = {American Physical Society},
  doi = {10.1103/PhysRevE.65.021402},
  urldate = {2026-08-11}
}

@article{Helbing_1995_Social,
  title = {Social force model for pedestrian dynamics},
  author = {Helbing, Dirk and Moln{\'a}r, P{\'e}ter},
  year = 1995,
  month = may,
  journal = {Phys. Rev. E},
  volume = {51},
  number = {5},
  pages = {4282--4286},
  publisher = {American Physical Society},
  doi = {10.1103/PhysRevE.51.4282},
  urldate = {2026-08-11}
}

@article{Nishiguchi_2018_Engineering,
  title = {Engineering bacterial vortex lattice via direct laser lithography},
  author = {Nishiguchi, Daiki and Aranson, Igor S. and Snezhko, Alexey and Sokolov, Andrey},
  year = 2018,
  month = oct,
  journal = {Nat. Commun.},
  volume = {9},
  number = {1},
  pages = {4486},
  publisher = {Nature Publishing Group},
  issn = {2041-1723},
  doi = {10.1038/s41467-018-06842-6},
  urldate = {2026-08-11},
  copyright = {2018 This is a U.S. Government work and not under copyright protection in the US; foreign copyright protection may apply}
}

@article{Rex_2007_Lane,
  title = {Lane formation in oppositely charged colloids driven by an electric field: chaining and two-dimensional crystallization},
  shorttitle = {Lane Formation in Oppositely Charged Colloids Driven by an Electric Field},
  author = {Rex, M. and L{\"o}wen, H.},
  year = 2007,
  month = may,
  journal = {Phys. Rev. E},
  volume = {75},
  number = {5},
  pages = {051402},
  publisher = {American Physical Society},
  doi = {10.1103/PhysRevE.75.051402},
  urldate = {2026-08-11}
}

@article{Wioland_2013_Confinement,
  title = {Confinement stabilizes a bacterial suspension into a spiral vortex},
  author = {Wioland, Hugo and Woodhouse, Francis G. and Dunkel, J{\"o}rn and Kessler, John O. and Goldstein, Raymond E.},
  year = 2013,
  month = jun,
  journal = {Phys. Rev. Lett.},
  volume = {110},
  number = {26},
  pages = {268102},
  publisher = {American Physical Society},
  doi = {10.1103/PhysRevLett.110.268102},
  urldate = {2026-08-11}
}

@article{Wioland_2016_Ferromagnetic,
  title = {Ferromagnetic and antiferromagnetic order in bacterial vortex lattices},
  author = {Wioland, Hugo and Woodhouse, Francis G. and Dunkel, J{\"o}rn and Goldstein, Raymond E.},
  year = 2016,
  month = apr,
  journal = {Nat. Phys.},
  volume = {12},
  number = {4},
  pages = {341--345},
  publisher = {Nature Publishing Group},
  issn = {1745-2481},
  doi = {10.1038/nphys3607},
  urldate = {2026-08-11},
  copyright = {2016 Springer Nature Limited}
}

@article{Fily_2014_Dynamicsb,
  title = {Dynamics of self-propelled particles under strong confinement},
  author = {Fily, Yaouen and Baskaran, Aparna and Hagan, Michael F.},
  year = 2014,
  month = aug,
  journal = {Soft Matter},
  volume = {10},
  number = {30},
  pages = {5609--5617},
  issn = {1744-683X},
  doi = {10.1039/c4sm00975d},
  urldate = {2026-10-28}
}

@article{Poissonnier_2019_Experimental,
  title = {Experimental investigation of ant traffic under crowded conditions},
  author = {Poissonnier, Laure-Anne and Motsch, Sebastien and Gautrais, Jacques and Buhl, Camille and Dussutour, Audrey},
  editor = {King, Andrew J and Donoso, David and Goldman, Daniel I},
  year = 2019,
  month = oct,
  journal = {eLife},
  volume = {8},
  pages = {e48945},
  publisher = {eLife Sciences Publications, Ltd},
  issn = {2050-084X},
  doi = {10.7554/eLife.48945},
  urldate = {2026-10-28}
}

@article{Souslov_2017_Topological,
  title = {Topological sound in active-liquid metamaterials},
  author = {Souslov, Anton and {van Zuiden}, Benjamin C. and Bartolo, Denis and Vitelli, Vincenzo},
  year = 2017,
  month = nov,
  journal = {Nat. Phys.},
  volume = {13},
  number = {11},
  pages = {1091--1094},
  publisher = {Nature Publishing Group},
  issn = {1745-2481},
  doi = {10.1038/nphys4193},
  urldate = {2024-04-15},
  copyright = {2017 Springer Nature Limited}
}

@article{Vissers_2011_Lane,
  title = {Lane formation in driven mixtures of oppositely charged colloids},
  author = {Vissers, Teun and Wysocki, Adam and Rex, Martin and L{\"o}wen, Hartmut and Royall, C. Patrick and Imhof, Arnout and van Blaaderen, Alfons},
  year = 2011,
  journal = {Soft Matter},
  volume = {7},
  number = {6},
  pages = {2352--2356},
  issn = {1744-683X, 1744-6848},
  doi = {10.1039/c0sm01343a},
  urldate = {2026-09-29}
}

@article{Wioland_2016_Directed,
  title = {Directed collective motion of bacteria under channel confinement},
  author = {Wioland, H and Lushi, E and Goldstein, R E},
  year = 2016,
  month = jul,
  journal = {New J. Phys.},
  volume = {18},
  number = {7},
  pages = {075002},
  publisher = {IOP Publishing},
  issn = {1367-2630},
  doi = {10.1088/1367-2630/18/7/075002},
  urldate = {2026-10-28}
}

@article{Hardouin_2020_Active,
  title = {Active microfluidic transport in two-dimensional handlebodies},
  author = {Hardo{\"u}in, J{\'e}r{\^o}me and Laurent, Justine and {Lopez-Leon}, Teresa and {Ign{\'e}s-Mullol}, Jordi and Sagu{\'e}s, Francesc},
  year = 2020,
  month = oct,
  journal = {Soft Matter},
  volume = {16},
  number = {40},
  pages = {9230--9241},
  issn = {1744-683X},
  doi = {10.1039/d0sm00610f},
  urldate = {2026-10-28}
}

@article{Yu_2024_Competition,
  title = {Competition between lanes and transient jammed clusters in driven binary mixtures},
  author = {Yu, Honghao and Jack, Robert L.},
  year = 2024,
  month = feb,
  journal = {Phys. Rev. E},
  volume = {109},
  number = {2},
  pages = {024123},
  publisher = {American Physical Society},
  doi = {10.1103/PhysRevE.109.024123},
  urldate = {2026-10-28}
}

@article{Zhang_2026_Programming,
  title = {Programming active-molecule dynamics via intramolecular nonreciprocity},
    author = {Zhang, Ye and Xiao, Meng and Wan, Duanduan},
  year = 2026,
  month = oct,
  journal = {Newton},
  pages = {100718},
  publisher = {Cell Press},
  issn = {2950-6360},
  doi = {10.1016/j.newton.2026.100718},
  urldate = {2026-10-29}
}

@article{Zhang_2025_Self-propelled,
  title = {Self-propelled particles undergoing cyclic transitions},
  author = {Zhang, Ye and Wan, Duanduan},
  year = 2025,
  month = aug,
  journal = {Phys. Rev. Research},
  volume = {7},
  number = {3},
  pages = {L032040},
  publisher = {American Physical Society},
  doi = {10.1103/bxmn-hzwh},
  urldate = {2026-02-06}
}

@article{Anderson_2020_HOOMDblue,
  title = {{HOOMD-blue}: a {Python} package for high-performance molecular dynamics and hard particle {Monte Carlo} simulations},
  author = {Anderson, Joshua A. and Glaser, Jens and Glotzer, Sharon C.},
  year = {2020},
  journal = {Comput. Mater. Sci.},
  volume = {173},
  pages = {109363},
  doi = {10.1016/j.commatsci.2019.109363},
}

@article{Reichhardt_2018_Velocity,
  title = {Velocity force curves, laning, and jamming for oppositely driven disk systems},
  author = {Reichhardt, C. and Reichhardt, C. J. O.},
  journal = {Soft Matter},
  volume = {14},
  number = {4},
  pages = {490--498},
  year = {2018},
  doi = {10.1039/C7SM02162C},
  url = {https://doi.org/10.1039/C7SM02162C},
}

@article{Chien__Dynamics,
  title = {Dynamics of the {IFT} machinery at the ciliary tip},
  author = {Chien, Alexander and Shih, Sheng Min and Bower, Raqual and Tritschler, Douglas and Porter, Mary E. and Yildiz, Ahmet},
  year = {2017},
  month = sep,
  journal = {eLife},
  volume = {6},
  pages = {e28606},
  issn = {2050-084X},
  doi = {10.7554/eLife.28606},
  urldate = {2026-11-22},
  pmcid = {PMC5662288},
  pmid = {28930071}
}

@article{Dussutour_2005_Temporal,
  title = {Temporal organization of bi-directional traffic in the ant {Lasius niger} ({L}.)},
  author = {Dussutour, Audrey and Deneubourg, Jean-Louis and Fourcassi{\'e}, Vincent},
  year = {2005},
  month = aug,
  journal = {J. Exp. Biol.},
  volume = {208},
  number = {15},
  pages = {2903--2912},
  issn = {0022-0949},
  doi = {10.1242/jeb.01711},
  urldate = {2026-11-22}
}

@article{Niese_2020_Apparent,
  title = {Apparent phototaxis enabled by {Brownian} motion},
  author = {Niese, Lukas and Wang, Linlin and Das, Sayan and Simmchen, Juliane},
  year = {2020},
  month = dec,
  journal = {Soft Matter},
  volume = {16},
  number = {47},
  pages = {10585--10590},
  issn = {1744-683X},
  doi = {10.1039/d0sm01603a},
  urldate = {2026-11-22}
}

@article{Costa_2023_Public,
  title = {Public transport commuting analytics: A longitudinal study based on {GPS} tracking and unsupervised learning},
  author = {Costa, Mariana A. and Marra, Alessio D. and Corman, Francesco},
  year = {2023},
  month = aug,
  journal = {Data Sci. Transp.},
  volume = {5},
  number = {3},
  pages = {15},
  issn = {2948-1368},
  doi = {10.1007/s42421-023-00077-8},
  urldate = {2026-11-29}
}

@article{Czaczkes_2013_Ant,
  title = {Ant foraging on complex trails: Route learning and the role of trail pheromones in {Lasius niger}},
  author = {Czaczkes, Tomer J. and Gr{\"u}ter, Christoph and Ellis, Laura and Wood, Elizabeth and Ratnieks, Francis L. W.},
  year = {2013},
  journal = {J. Exp. Biol.},
  volume = {216},
  number = {2},
  pages = {188--197},
  doi = {10.1242/jeb.076570}
}

@article{Wingfield_2017_IFT,
  title = {{IFT} trains in different stages of assembly queue at the ciliary base for consecutive release into the cilium},
  author = {Wingfield, Jenna L. and Mengoni, Ilaria and Bomberger, Heather and Jiang, Yu-Yang and Walsh, Jonathon D. and Brown, Jason M. and Picariello, Tyler and Cochran, Deborah A. and Zhu, Bing and Pan, Junmin and Eggenschwiler, Jonathan and Gaertig, Jacek and Witman, George B. and Kner, Peter and Lechtreck, Karl},
  year = {2017},
  journal = {eLife},
  volume = {6},
  pages = {e26609},
  doi = {10.7554/eLife.26609}
}

@article{Lozano_2016_Phototaxis,
  title = {Phototaxis of synthetic microswimmers in optical landscapes},
  author = {Lozano, Celia and ten Hagen, Borge and L{\"o}wen, Hartmut and Bechinger, Clemens},
  year = {2016},
  journal = {Nat. Commun.},
  volume = {7},
  pages = {12828},
  doi = {10.1038/ncomms12828}
}

@article{Moussaid_2011_Simple,
  title = {How simple rules determine pedestrian behavior and crowd disasters},
  author = {Moussa{\"i}d, Mehdi and Helbing, Dirk and Theraulaz, Guy},
  journal = {Proc. Natl. Acad. Sci. U.S.A.},
  year = {2011},
  volume = {108},
  number = {17},
  pages = {6884--6888},
  doi = {10.1073/pnas.1016507108}
}

@article{Vissers_2011_Band,
  title = {Band formation in mixtures of oppositely charged colloids driven by an ac electric field},
  author = {Vissers, Teun and van Blaaderen, Alfons and Imhof, Arnout},
  journal = {Phys. Rev. Lett.},
  year = {2011},
  volume = {106},
  number = {22},
  pages = {228303},
  doi = {10.1103/PhysRevLett.106.228303}
}

\end{document}


\title{Supplemental Material for\\[0.5ex]
``Spontaneous chirality in cyclic active counterflow''}

\author{Ye Zhang}
\affiliation{Key Laboratory of Artificial Micro- and Nano-structures of Ministry of Education and School of Physics, Wuhan University, Wuhan 430072, China}

\author{Meng Xiao}
\email{phxiao@whu.edu.cn}
\affiliation{Key Laboratory of Artificial Micro- and Nano-structures of Ministry of Education and School of Physics, Wuhan University, Wuhan 430072, China}
\affiliation{Wuhan Institute of Quantum Technology, Wuhan 430206, China}

\author{Duanduan Wan}
\email{ddwan@whu.edu.cn}
\affiliation{Key Laboratory of Artificial Micro- and Nano-structures of Ministry of Education and School of Physics, Wuhan University, Wuhan 430072, China}
\maketitle

\tableofcontents
\newpage

\supsection{Model geometry and target-direction fields}
\label{sec:sm_model}

We define the channel and annular geometries and the corresponding target-direction fields used in the particle simulations.

\supsubsection{Channel geometry and target-direction fields}
\label{sec:sm_model_wave}

\begin{figure}[H]
    \centering
    \includegraphics[width=0.9\linewidth]{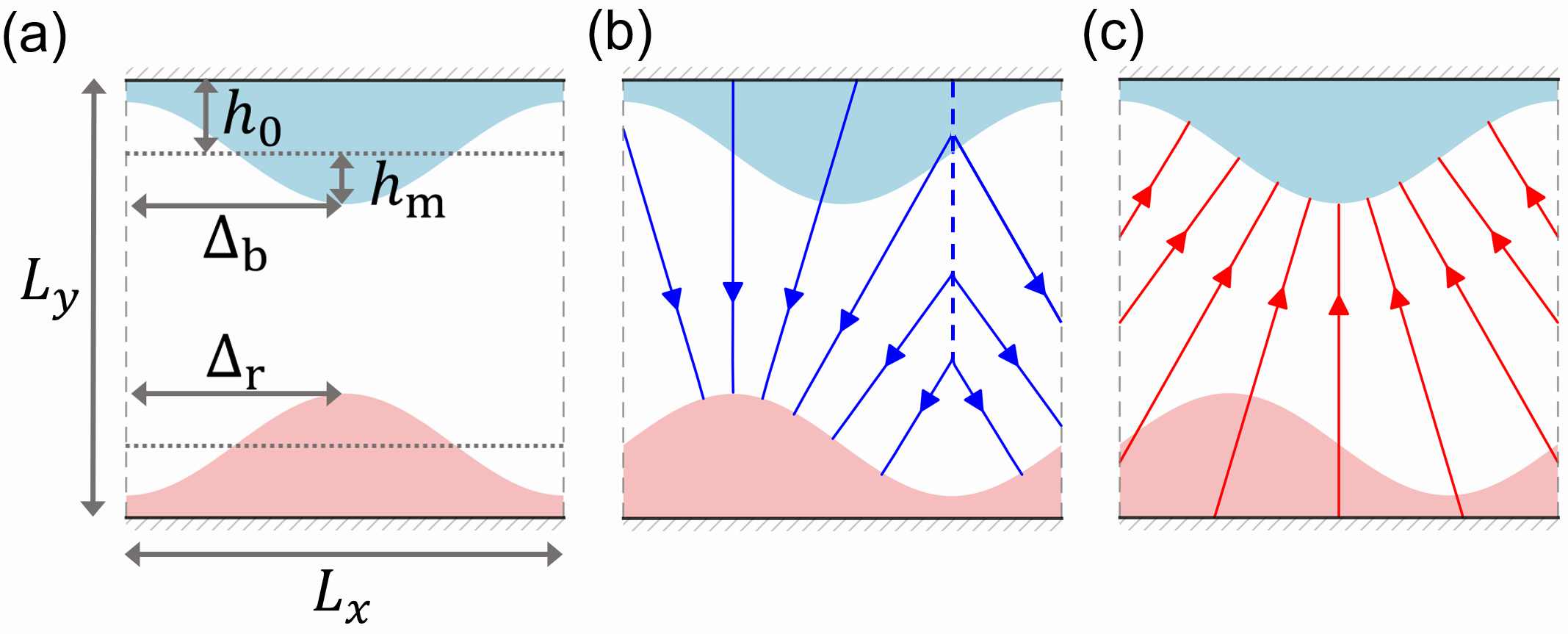}
\caption{
Channel geometry and target-direction fields for $\widetilde{\Delta}_{\mathrm{br}}=0.5$.
(a) Channel geometry and geometric parameters. The light-blue and light-red shaded regions denote the two target regions, separated by the neutral transport region. The mean target-region height, modulation amplitude, and lateral shifts of the two interfaces are denoted by $h_0$, $h_{\mathrm m}$, $\Delta_{\mathrm b}$, and $\Delta_{\mathrm r}$, respectively.
(b) Field lines of the target-direction field $\beta_{\mathrm b}(\bm r)$ for particles targeting the light-red region. The dashed line marks the set of points at which the nearest point on the red interface is not unique: each point on this line has two distinct, equally distant nearest points on the red interface. The nearest-point construction therefore yields two possible target directions along this line, corresponding to the two families of field lines shown on either side.
(c) Field lines of the target-direction field $\beta_{\mathrm r}(\bm r)$ for particles targeting the light-blue region. Arrows in (b,c) indicate the local directions of the corresponding target-direction fields.
}
\label{fig:sm_wave_boundary_beta}
\end{figure}

The particles occupy a rectangular channel
$-L_x/2\le x<L_x/2$ and $-L_y/2\le y\le L_y/2$, with periodic boundary
conditions along $x$ and repulsive WCA walls at $y=\pm L_y/2$.
For each planar wall $w$, let $\hat{\bm n}_w$ denote the inward unit normal
and choose an arbitrary reference point $\bm r_{0w}$ on the wall.
The perpendicular distance from particle $i$ to the wall is then
\begin{equation}
d_{iw}
=
\hat{\bm n}_w\cdot(\bm r_i-\bm r_{0w}).
\label{eq:sm_channel_wall_distance}
\end{equation}
Because $\hat{\bm n}_w$ is normal to the wall, this expression is
independent of the particular choice of $\bm r_{0w}$ along the wall.
For a particle inside the channel,
$d_{iw}=L_y/2-y_i$ for the top wall and
$d_{iw}=y_i+L_y/2$ for the bottom wall.

Two sinusoidally modulated, permeable interfaces divide the channel into
light-blue and light-red target regions separated by a neutral transport
region, as illustrated in Fig.~\ref{fig:sm_wave_boundary_beta}(a).
The vertical positions of the two interfaces are
\begin{align}
y_{\mathrm b}(x)
&=
\frac{L_y}{2}
-h_0
-h_{\mathrm m}\sin\!\left[
\frac{2\pi}{L_x}(x+\Delta_{\mathrm b})
\right],
\label{eq:sm_blue_interface}
\\
y_{\mathrm r}(x)
&=
-\frac{L_y}{2}
+h_0
+h_{\mathrm m}\sin\!\left[
\frac{2\pi}{L_x}(x+\Delta_{\mathrm r})
\right].
\label{eq:sm_red_interface}
\end{align}
Here $h_0$ is the mean height of each target region,
$h_{\mathrm m}$ is the common modulation amplitude, and
$\Delta_{\mathrm b}$ and $\Delta_{\mathrm r}$ specify the lateral shifts
of the blue and red interfaces, respectively.
The regions above $y_{\mathrm b}(x)$ and below $y_{\mathrm r}(x)$ form the
light-blue and light-red target regions, respectively, while the region
between them is neutral. The interfaces are permeable and exert no
mechanical force.

The normalized relative interface offset is
\begin{equation}
\widetilde{\Delta}_{\mathrm{br}}
=
\frac{2(\Delta_{\mathrm b}-\Delta_{\mathrm r})}{L_x}.
\label{eq:sm_boundary_offset}
\end{equation}
The corresponding relative phase shift between the two sinusoidal
modulations is
$\Phi_{\mathrm{br}}=\pi\widetilde{\Delta}_{\mathrm{br}}$.
Thus, $\widetilde{\Delta}_{\mathrm{br}}=0$ and $1$ correspond to relative
phase shifts of $0$ and $\pi$, respectively.
Because shifting either interface by one spatial period $L_x$ leaves the
geometry unchanged, geometries related by
$\widetilde{\Delta}_{\mathrm{br}}\to
\widetilde{\Delta}_{\mathrm{br}}+2$
are equivalent.
For $\widetilde{\Delta}_{\mathrm{br}}=0$ and $1$, the two interfaces share
a common vertical mirror axis, whereas intermediate offsets
$0<\widetilde{\Delta}_{\mathrm{br}}<1$ break this reflection symmetry.

For a particle with marker $\mathrm b$, the target-direction field
$\beta_{\mathrm b}(\bm r)$ points from its position
$\bm r=(x,y)$ toward the nearest point on the red interface.
Away from positions where the nearest point is degenerate, the horizontal
coordinate $x_{\mathrm r}^*$ of the unique nearest point is determined by
\begin{equation}
x_{\mathrm r}^*
=
\operatorname*{arg\,min}_{x'\in[-L_x/2,L_x/2)}
\left\{
\left[
x'-x-L_x\operatorname{round}\!\left(\frac{x'-x}{L_x}\right)
\right]^2
+
\left[y_{\mathrm r}(x')-y\right]^2
\right\}.
\label{eq:sm_nearest_boundary_point}
\end{equation}
The first term gives the squared minimum-image displacement along the
periodic $x$ direction, while the second gives the squared vertical
displacement. The corresponding target-direction angle is
\begin{equation}
\beta_{\mathrm b}(\bm r)
=
\operatorname{atan2}\!\left[
y_{\mathrm r}\!\left(x_{\mathrm r}^*\right)-y,\,
x_{\mathrm r}^*-x
-L_x\operatorname{round}\!\left(
\frac{x_{\mathrm r}^*-x}{L_x}
\right)
\right].
\label{eq:sm_target_angle_b}
\end{equation}
Thus, Eq.~\eqref{eq:sm_nearest_boundary_point} identifies the nearest point
on the red interface while accounting for periodicity along $x$, and
Eq.~\eqref{eq:sm_target_angle_b} gives the polar angle of the
minimum-image displacement from the particle to this point.
The field $\beta_{\mathrm r}(\bm r)$ is constructed analogously by
exchanging the red and blue interfaces and therefore points toward the
nearest point on the blue interface.

The field lines shown in Figs.~\ref{fig:sm_wave_boundary_beta}(b)
and \ref{fig:sm_wave_boundary_beta}(c) are obtained by integrating
\begin{equation}
\frac{\mathrm d\bm r}{\mathrm d\ell}
=
\left(\cos\beta_s(\bm r),\sin\beta_s(\bm r)\right),
\qquad s\in\{\mathrm b,\mathrm r\},
\label{eq:sm_target_field_lines}
\end{equation}
where $\ell$ parameterizes distance along a field line.
These field lines are straight-line segments wherever the nearest target
point is uniquely defined.

To see this, let $\bm p$ be the unique nearest point on the target
interface to $\bm r$, including periodic images.
For a point
\[
\bm r_\lambda=(1-\lambda)\bm r+\lambda\bm p,
\qquad 0\leq\lambda<1,
\]
along the segment connecting $\bm r$ to $\bm p$, and for any point
$\bm q$ on the target interface, the triangle inequality gives
\begin{equation}
\begin{aligned}
|\bm r_\lambda-\bm q|
&\geq
|\bm r-\bm q|-|\bm r-\bm r_\lambda|
\\
&=
|\bm r-\bm q|-\lambda|\bm r-\bm p|
\\
&\geq
(1-\lambda)|\bm r-\bm p|
\\
&=
|\bm r_\lambda-\bm p|.
\end{aligned}
\label{eq:sm_nearest_point_proof}
\end{equation}
Thus, $\bm p$ remains the nearest target point along the segment.
Moreover,
\[
\bm p-\bm r_\lambda
=
(1-\lambda)(\bm p-\bm r),
\]
so the direction toward $\bm p$ remains unchanged along the segment.
Equation~\eqref{eq:sm_target_field_lines} therefore generates a straight
field line directed toward the nearest point on the target interface.

The blue dashed line in Fig.~\ref{fig:sm_wave_boundary_beta}(b) marks
positions for which two distinct points on the red interface are equally
close and both minimize the distance. At these positions,
$\beta_{\mathrm b}(\bm r)$ is not uniquely defined: the nearest-point
construction yields two possible target directions, corresponding to the
two families of field lines on either side of the dashed line.

\supsubsection{Annular geometry and target-direction fields}
\label{sec:sm_model_annulus_tangent}

\begin{figure}[H]
    \centering
    \includegraphics[width=0.6\linewidth]
    {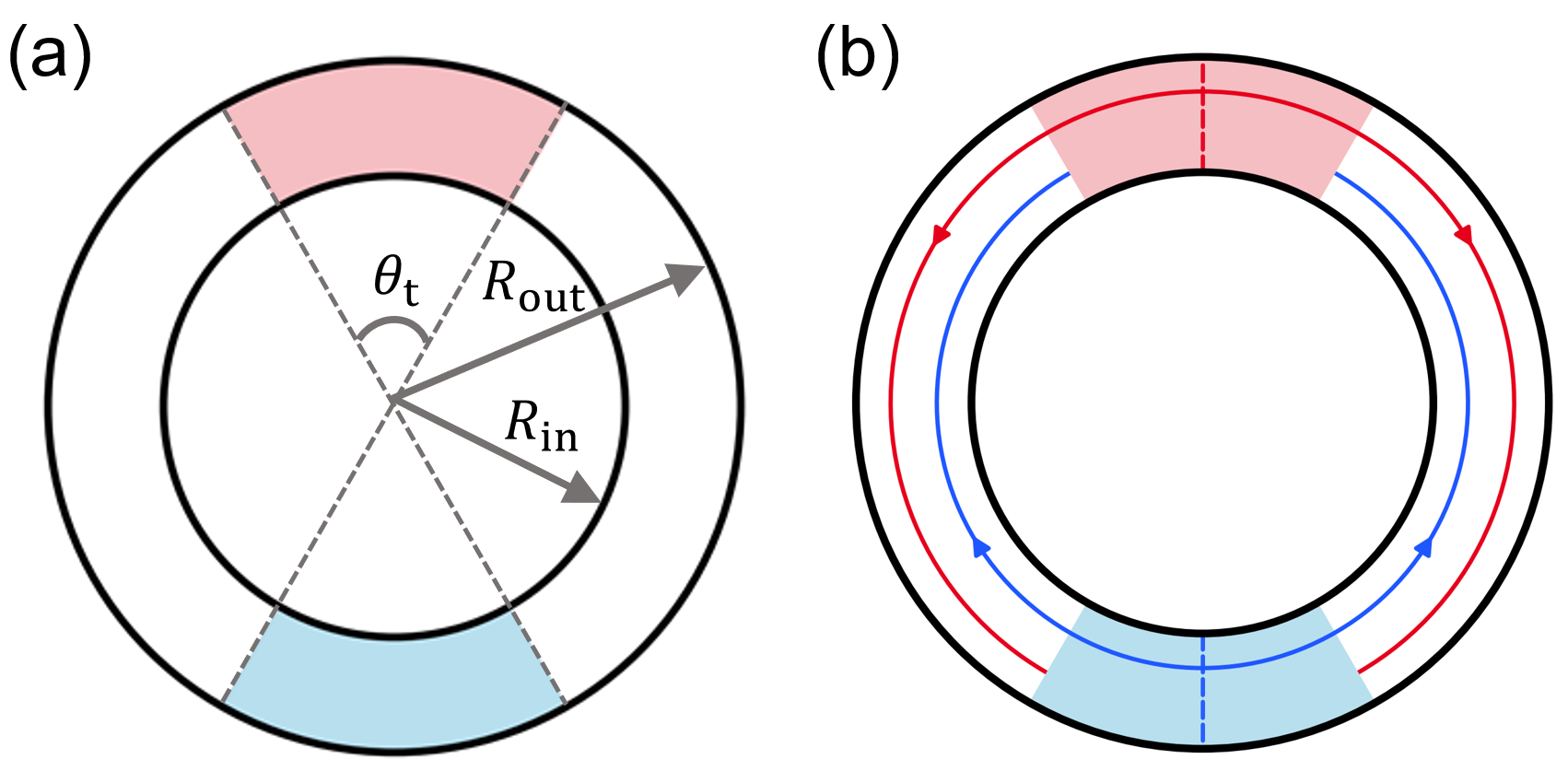}
    \caption{
Annular geometry and tangential target-direction fields.
(a) Annular geometry with inner and outer radii $R_{\mathrm{in}}$ and $R_{\mathrm{out}}$, light-blue and light-red target sectors of angular width $\theta_{\mathrm t}$, and the intervening neutral region.
(b) Tangential target-direction fields $\beta_{\mathrm b}(\bm r)$ (blue arrows, directed toward the light-red sector) and $\beta_{\mathrm r}(\bm r)$ (red arrows, directed toward the light-blue sector). Each field follows the shorter angular route toward its destination sector. For each marker, the corresponding dashed radial line marks where the clockwise and counterclockwise routes to the destination sector are equally long.
Here $R_{\mathrm{in}}=10$, $R_{\mathrm{out}}=15$, and $\theta_{\mathrm t}=\pi/3$.
}
\label{fig:sm_annulus_boundary_beta}
\end{figure}

We also consider the annular geometry shown in
Fig.~\ref{fig:sm_annulus_boundary_beta}(a). It retains the cyclic
retargeting rule and permeable target-region construction of the channel
geometry, while replacing the planar confinement by an annulus and the
target-direction fields by tangential ones.

For a particle at position $(x,y)$, we define the radial coordinate
$r=\sqrt{x^2+y^2}$ and the polar angle
$\phi=\operatorname{atan2}(y,x)\in[-\pi,\pi)$, measured counterclockwise
from the positive $x$ axis. Particles are confined between two concentric
repulsive circular WCA walls of radii $R_{\rm in}$ and $R_{\rm out}$.
For a particle at radial coordinate $r_i$, the perpendicular distances
to the inner and outer walls are
\begin{equation}
d_{i,\mathrm{in}}=r_i-R_{\rm in},
\qquad
d_{i,\mathrm{out}}=R_{\rm out}-r_i.
\label{eq:sm_annulus_wall_distance}
\end{equation}
The inner wall is present only for $R_{\rm in}>0$.

The light-red target sector is centered at $\phi=\pi/2$ and the light-blue
target sector at $\phi=-\pi/2$. The two sectors have the same angular
width $\theta_{\rm t}$, while the remainder of the annulus forms the
neutral region. Unless stated otherwise, $\theta_{\rm t}=\pi/3$.
As in the channel geometry, the target sectors are permeable, change only
the internal marker of a particle upon entry, and exert no mechanical
force.

At each position, the target-direction field is restricted to the two local
tangential directions. The preferred direction is chosen according to the
shorter angular route toward the marker-dependent destination sector:
\begin{equation}
\beta_s(\bm r)
=
\begin{cases}
\phi+\pi/2, & \text{if the CCW route is shorter},\\
\phi-\pi/2, & \text{if the CW route is shorter},
\end{cases}
\qquad
s\in\{\mathrm b,\mathrm r\},
\label{eq:sm_annulus_target_direction}
\end{equation}
with the resulting angle wrapped to $[-\pi,\pi)$.

Thus, $\beta_{\mathrm b}(\bm r)$ directs particles with marker
$\mathrm b$ toward the light-red target sector, whereas
$\beta_{\mathrm r}(\bm r)$ directs particles with marker
$\mathrm r$ toward the light-blue target sector.
Figure~\ref{fig:sm_annulus_boundary_beta}(b) shows both fields.
For each marker, the corresponding dashed radial line separates the regions
in which the shorter route is CW or CCW.

\supsection{Particle simulations and analysis methods}
\label{sec:sm_methods}

This section describes the particle simulations and the analysis procedures used throughout the work. We first specify the simulation parameters, initialization, particle dynamics, and numerical implementation, and then define the particle-current, transition-rate, and circulation measures used in the channel and annular geometries.

\supsubsection{Simulation setup and particle dynamics}
\label{sec:sm_particle_dynamics}

Particle simulations are performed by numerically integrating the overdamped Brownian equations of motion using HOOMD-blue \cite{Anderson_2020_HOOMDblue}. Each particle is described by its position $\bm r_i$ and orientation angle $\theta_i$, with propulsion direction $\bm n(\theta_i)=(\cos\theta_i,\sin\theta_i)$. The translational and rotational dynamics are
\begin{align}
\dot{\bm r}_i
&=
\frac{1}{\gamma}
\left[
F_0\bm n(\theta_i)
-
\nabla_i U_i
\right]
+
\sqrt{2D_{\mathrm t}}\,\bm\eta_i^{\mathrm t},
\label{eq:sm_trans}
\\
\dot{\theta}_i
&=
J\sin\!\left[
\beta_{s_i}(\bm r_i)-\theta_i
\right]
+
\sqrt{2D_{\mathrm r}}\,\eta_i^{\mathrm r},
\label{eq:sm_rot}
\end{align}
where
\begin{equation}
U_i
=
\sum_{j\neq i}U_{\mathrm{WCA}}(r_{ij})
+
U_{\mathrm{wall}}(\bm r_i)
\label{eq:sm_total_potential}
\end{equation}
is the total interaction potential experienced by particle $i$.
Here $\gamma$ is the translational drag coefficient, $F_0$ is the self-propulsion force, $D_{\mathrm t}$ and $D_{\mathrm r}$ are the translational and rotational diffusion coefficients, respectively, and $J$ sets the reorientation rate toward the target direction. The noises $\bm\eta_i^{\mathrm t}$ and $\eta_i^{\mathrm r}$ are independent Gaussian white noises with zero mean and unit strength.

The marker-dependent target-direction field $\beta_{s_i}(\bm r_i)$ is defined in Secs.~\ref{sec:sm_model_wave} and \ref{sec:sm_model_annulus_tangent} for the channel and annular geometries, respectively. Upon entering the light-blue or light-red target region, a particle adopts marker $\mathrm b$ or $\mathrm r$, respectively, and retains it until entering the opposite target region.

Particle--particle and particle--wall interactions are modeled by the
purely repulsive Weeks--Chandler--Andersen (WCA) potential
\begin{equation}
U_{\mathrm{WCA}}(q)
=
\begin{cases}
4\epsilon
\left[
\left(\dfrac{\sigma}{q}\right)^{12}
-
\left(\dfrac{\sigma}{q}\right)^6
\right]
+\epsilon,
& q<r_{\mathrm c},\\[0.8em]
0,
& q\ge r_{\mathrm c},
\end{cases}
\qquad
r_{\mathrm c}=2^{1/6}\sigma,
\label{eq:sm_wca}
\end{equation}
At $r_{\mathrm c}$, both the potential and its derivative vanish
continuously. For particle--particle interactions,
$q=r_{ij}=|\bm r_i-\bm r_j|$.
For particle--wall interactions, we use the effective WCA argument
\begin{equation}
q_{iw}
=
d_{iw}
+
\frac{2^{1/6}\sigma}{2},
\label{eq:sm_wall_effective_distance}
\end{equation}
where $w$ runs over the confining walls and $d_{iw}$ is the perpendicular
distance from the center of particle $i$ to wall $w$, as defined in
Eq.~\eqref{eq:sm_channel_wall_distance} for the channel walls and
Eq.~\eqref{eq:sm_annulus_wall_distance} for the annular walls.
With this shift, the WCA force vanishes at
$d_{iw}=2^{1/6}\sigma/2$.
The total wall potential acting on particle $i$ is
\begin{equation}
U_{\mathrm{wall}}(\bm r_i)
=
\sum_w U_{\mathrm{WCA}}(q_{iw}).
\label{eq:sm_total_wall_potential}
\end{equation}

The particle simulations are performed in reduced units with
$\sigma=k_{\mathrm B}T=\gamma=1$, and the WCA energy scale is set to
$\epsilon=1$. The translational diffusion coefficient is therefore
$D_{\mathrm t}=k_{\mathrm B}T/\gamma=1$, and the Brownian time is
\begin{equation}
\tau_{\mathrm B}
=
\frac{\sigma^2}{D_{\mathrm t}}
=
1.
\end{equation}
Unless stated otherwise, we set
$D_{\mathrm r}=3$, $J=10$, and
$\mathrm{Pe}=F_0\sigma/(k_{\mathrm B}T)=100$, corresponding to
$F_0=100$ and a free-particle propulsion speed
$v_0=F_0/\gamma=100$.
For the channel geometry, the default geometric parameters are
$L_x=L_y=30$, $h_0=5$, and $h_{\mathrm m}=3.5$.

The mean number density is defined as
\begin{equation}
\rho=\frac{N}{A},
\label{eq:sm_number_density}
\end{equation}
where $A$ is the nominal geometric area of the system,
\begin{equation}
A=
\begin{cases}
L_xL_y, & \text{channel},\\[0.3em]
\pi\left(R_{\mathrm out}^2-R_{\mathrm in}^2\right),
& \text{annulus}.
\end{cases}
\label{eq:sm_system_area}
\end{equation}
For a prescribed density $\rho$, the particle number is chosen as
$N=\operatorname{round}(\rho A)$.

Initial particle positions are generated from a triangular lattice covering
the particle-accessible region. The lattice spacing is chosen such that the
number of admissible sites exceeds $N$ and neighboring sites satisfy the
non-overlap criterion. Sites that would lead to overlap with a confining
wall are excluded, and $N$ sites are then selected uniformly at random
without replacement. This procedure produces overlap-free initial
configurations for both the channel and annular geometries.
Initial particle orientations are drawn independently and uniformly from
$[0,2\pi)$. Particles initially located in the light-blue and light-red
target regions are assigned markers $\mathrm b$ and $\mathrm r$,
respectively, whereas particles in the neutral region are assigned either
marker independently with equal probability.

The overdamped Brownian equations of motion are integrated using a time step $\Delta t=5\times10^{-6}\,\tau_{\mathrm B}$. The internal marker of each particle, and consequently the target-direction field associated with it, is updated every ten integration steps. Trajectory frames used for subsequent analysis are stored at intervals of $0.01\,\tau_{\mathrm B}$, and independent random seeds are used for different realizations.

\supsubsection{Particle-current, transition-rate, and circulation analysis}
\label{sec:sm_current_transition_circulation}

The particle-current field and transition rate are constructed from the
stored particle trajectories. Throughout this subsection, time is expressed
in units of the Brownian time $\tau_{\mathrm B}$. Trajectory frames are
stored at intervals
$\Delta t_{\mathrm f}=0.01\,\tau_{\mathrm B}$.
Let $k$ index the stored frames, with $t_k$ denoting the time of the
$k$th frame. For two consecutive stored frames, the finite-displacement
velocity of particle $i$ is defined as
\begin{equation}
\bm v_i(t_k)
=
\frac{
\bm r_i(t_k+\Delta t_{\mathrm f})-\bm r_i(t_k)
}{
\Delta t_{\mathrm f}
}.
\label{eq:sm_particle_velocity}
\end{equation}
For the channel geometry, the displacement along the periodic $x$ direction
is calculated using the minimum-image displacement across the periodic
boundary, while the displacement along $y$ is taken directly.
For the annular geometry, which has no periodic spatial boundary, the
displacement is simply the Cartesian difference between the two stored
positions.

For both geometries, the particle velocities are spatially coarse-grained on
a regular $60\times60$ Cartesian grid.
For the channel geometry, the grid covers the full $L_x\times L_y$ domain,
with $\Delta x=L_x/60$ and $\Delta y=L_y/60$.
For the annular geometry, the grid covers the square enclosing the outer
circular boundary,
$-R_{\rm out}\leq x,y\leq R_{\rm out}$, with
$\Delta x=\Delta y=2R_{\rm out}/60$.
We use $m$ and $n$ to index the grid cells along the $x$ and $y$
directions, respectively. Let $\bm r_{mn}$ denote the center of cell
$(m,n)$, whose area is $\Delta A=\Delta x\,\Delta y$, and let
$\mathcal C_{mn}(t_k)$ denote the set of particles located in that cell at
time $t_k$.
The frame-resolved particle-current field is defined as
\begin{equation}
\bm j_{\rm fr}(\bm r_{mn},t_k)
=
\frac{1}{\Delta A}
\sum_{i\in\mathcal C_{mn}(t_k)}
\bm v_i(t_k).
\label{eq:sm_particle_current}
\end{equation}
This quantity is equivalent to the local number density multiplied by the
local mean particle velocity and therefore retains the local
particle-number weighting; $\bm j_{\rm fr}=0$ for an empty cell.
The same coarse-grained current field is used for visualization and for the
circulation analysis below.

For the same interval
$[t_k,t_k+\Delta t_{\mathrm f}]$, let
$\Delta N_{\mathrm{trans}}(t_k)$ denote the number of marker-switching
events. The corresponding frame-resolved transition rate per particle is
\begin{equation}
\mathcal R_{\rm tr,fr}(t_k)
=
\frac{
\Delta N_{\mathrm{trans}}(t_k)
}{
N\Delta t_{\mathrm f}
}.
\label{eq:sm_raw_transition_rate}
\end{equation}

To suppress short-time fluctuations, both quantities are averaged over a
trailing window of duration
$T_{\mathrm w}=5\,\tau_{\mathrm B}$.
Since $\Delta t_{\mathrm f}=0.01\,\tau_{\mathrm B}$, each window contains
$M=T_{\mathrm w}/\Delta t_{\mathrm f}=500$ consecutive frame intervals.
Let $t_p$ denote the end time of a given averaging window. The
window-averaged particle-current field and transition rate are defined as
\begin{equation}
\bm j(\bm r_{mn},t_p)
=
\frac{1}{M}
\sum_{k=p-M}^{p-1}
\bm j_{\rm fr}(\bm r_{mn},t_k),
\label{eq:sm_field_window_average}
\end{equation}
and
\begin{equation}
\mathcal R_{\rm tr}(t_p)
=
\frac{1}{M}
\sum_{k=p-M}^{p-1}
\mathcal R_{\rm tr,fr}(t_k),
\label{eq:sm_field_window_transition_rate}
\end{equation}
respectively.
The window-averaged observables are sampled every 100 frame intervals,
corresponding to an interval of $1\,\tau_{\mathrm B}$ between successive
samples. Thus, consecutive $5\,\tau_{\mathrm B}$ averaging windows overlap
and their end times are separated by $1\,\tau_{\mathrm B}$.

In Figs.~\ref*{main:fig:model_overview}(d--f) of the main text, the particle positions correspond to the
final stored trajectory frame, whereas the overlaid particle-current field
is obtained by averaging the final five window-averaged current fields.

For the channel geometry, the particle-current circulation within a
rectangular candidate region $\mathcal B$ is defined as
\begin{equation}
\Gamma_{\mathcal B}(t_p)
=
\int_{\mathcal B}
\left(\nabla\times\bm j\right)_z\,\mathrm dA
=
\oint_{\partial\mathcal B}
\bm j(\bm r,t_p)\cdot\mathrm d\bm\ell ,
\label{eq:sm_grid_circulation}
\end{equation}
where the second equality follows from Green's theorem.
The boundary $\partial\mathcal B$ is traversed counterclockwise.
Numerically, the line integral is evaluated directly along the four sides
of the rectangular box. Horizontal boundary segments contribute
$\pm j_x\Delta x$, while vertical boundary segments contribute
$\pm j_y\Delta y$, with the signs determined by the direction of the
counterclockwise contour. This discrete line-integral evaluation avoids
explicit spatial differentiation of the coarse-grained current field.

The candidate boxes have fixed dimensions
$L_x/2\times L_y/2$. Their vertical centers are fixed at the channel
midline, while their horizontal positions are scanned along the periodic
$x$ direction. The box with the largest circulation magnitude is
\begin{equation}
\mathcal B^*(t_p)
=
\operatorname{arg}\,
\max_{\mathcal B}
\left|
\Gamma_{\mathcal B}(t_p)
\right|,
\label{eq:sm_box_selection}
\end{equation}
and the reported channel circulation is
\begin{equation}
\Gamma_{\rm box}(t_p)
=
\Gamma_{\mathcal B^*}(t_p).
\label{eq:sm_box_circulation}
\end{equation}
Thus, the sign of the circulation is retained after maximizing its
magnitude: positive $\Gamma_{\rm box}$ corresponds to counterclockwise
circulation and negative $\Gamma_{\rm box}$ to clockwise circulation.

For the annular geometry, define the circulation-analysis region
$\mathcal A_{\rm c}$ as the annulus bounded by
\[
R_{\rm in}+\frac{2^{1/6}\sigma}{2}
\leq r\leq
R_{\rm out}-\frac{2^{1/6}\sigma}{2}.
\]
The circulation over this region is
\begin{equation}
\Gamma_{\rm ann}(t_p)
=
\int_{\mathcal A_{\rm c}}
\left(\nabla\times\bm j\right)_z\,\mathrm dA
=
\oint_{r=R_{\rm out}-2^{1/6}\sigma/2}
\bm j\cdot\mathrm d\bm\ell
-
\oint_{r=R_{\rm in}+2^{1/6}\sigma/2}
\bm j\cdot\mathrm d\bm\ell .
\label{eq:sm_annular_circulation}
\end{equation}
Both circular contours in the last expression are parameterized
counterclockwise. The minus sign for the inner contour accounts for the
opposite orientation required for the positively oriented boundary of an
annulus. The window-averaged particle current along each circular contour is obtained by bilinear interpolation from the current values at neighboring Cartesian-grid cell centers.

\supsubsection{Sampling and averaging}
\label{sec:sm_sampling_statistics}

For the channel results in Fig.~\ref*{main:fig:gamma-r_tr-fraction-fig2} and \ref*{main:fig:geometry_dependence} of the main text, we perform 40 independent realizations per parameter point for $\rho<1.3$ and 100 for $\rho\geq1.3$, using a distinct random seed for each realization. In Figs.~\ref*{main:fig:gamma-r_tr-fraction-fig2}(a,b), $\Gamma_{\rm box}$ and $\mathcal R_{\rm tr}$ are evaluated using the last valid averaging window of each realization. For visualization, the blue open circles show 40 realizations at each density: all 40 realizations are shown for $\rho<1.3$, whereas 40 realizations are randomly selected from the 100 realizations for $\rho\geq1.3$. The yellow curves are calculated using all realizations. In Fig.~\ref*{main:fig:gamma-r_tr-fraction-fig2}(a), the two branches show $\pm\langle|\Gamma_{\rm box}|\rangle$, obtained by averaging $|\Gamma_{\rm box}|$ over all realizations at each density and then assigning the two signs. In Fig.~\ref*{main:fig:gamma-r_tr-fraction-fig2}(b), the yellow curve shows $\langle\mathcal R_{\rm tr}\rangle$.

For the annular results in Fig.~\ref*{main:fig:annulus_unidirectional}(c), we perform 40 independent realizations at each density, using distinct random seeds. The blue open circles show the last-window values of $\Gamma_{\rm ann}$ for all 40 realizations. The two yellow branches show $\pm\langle|\Gamma_{\rm ann}|\rangle$, obtained by averaging $|\Gamma_{\rm ann}|$ over all 40 realizations at each density and then assigning the two signs.

The state fractions in Fig.~\ref*{main:fig:gamma-r_tr-fraction-fig2}(c) and Fig.~\ref*{main:fig:geometry_dependence} are calculated using all valid window-averaged samples whose window end times lie within the final $20\,\tau_{\mathrm B}$ of each realization. Each sample is classified individually according to the criteria in Sec.~\ref{sec:sm_collective_state_classification}, and the resulting counts are pooled over all realizations at the same parameter point.

\supsection{Collective-state classification and switching}
\label{sec:sm_collective_state_classification}

We classify each window-averaged sample using the box circulation
$\Gamma_{\rm box}$ and the per-particle transition rate
$\mathcal R_{\rm tr}$. The classification thresholds are
$|\Gamma_{\rm box}|=300\,\tau_{\mathrm B}^{-1}$ and
$\mathcal R_{\rm tr}=5\times10^{-2}\,\tau_{\mathrm B}^{-1}$.
A CCW circulating state satisfies
\[
\Gamma_{\rm box}>300\,\tau_{\mathrm B}^{-1},
\qquad
\mathcal R_{\rm tr}>5\times10^{-2}\,\tau_{\mathrm B}^{-1},
\]
whereas a CW circulating state satisfies
\[
\Gamma_{\rm box}<-300\,\tau_{\mathrm B}^{-1},
\qquad
\mathcal R_{\rm tr}>5\times10^{-2}\,\tau_{\mathrm B}^{-1}.
\]
Samples with
$|\Gamma_{\rm box}|\leq300\,\tau_{\mathrm B}^{-1}$
are classified as noncirculating transport when
$\mathcal R_{\rm tr}>5\times10^{-2}\,\tau_{\mathrm B}^{-1}$,
and as jammed when
$\mathcal R_{\rm tr}\leq5\times10^{-2}\,\tau_{\mathrm B}^{-1}$.

A very small fraction of samples satisfy
$|\Gamma_{\rm box}|>300\,\tau_{\mathrm B}^{-1}$ while
$\mathcal R_{\rm tr}\leq5\times10^{-2}\,\tau_{\mathrm B}^{-1}$,
and therefore fall outside the four defined categories. These samples
are excluded when calculating the state fractions in
Figs.~\ref*{main:fig:gamma-r_tr-fraction-fig2}(c) and \ref*{main:fig:geometry_dependence}
of the main text, which are normalized over the remaining classified
samples.

As discussed in the main text [Fig.~\ref*{main:fig:model_overview}(e,f)], the channel geometry supports jammed and circulating states under identical control parameters. These collective states can persist for long times, while transitions between them can also occur. To illustrate their temporal persistence and switching dynamics, we examine representative trajectories at fixed density $\rho=1.3$ for three relative interface offsets, $\widetilde{\Delta}_{\mathrm{br}}=0$, $0.5$, and $1$. We follow the window-averaged box circulation $\Gamma_{\rm box}(t)$ and per-particle transition rate $\mathcal R_{\rm tr}(t)$ over $t/\tau_{\mathrm B}\in[250,500]$.

\begin{figure}[htb!]
    \centering
    \includegraphics[width=0.7\linewidth]{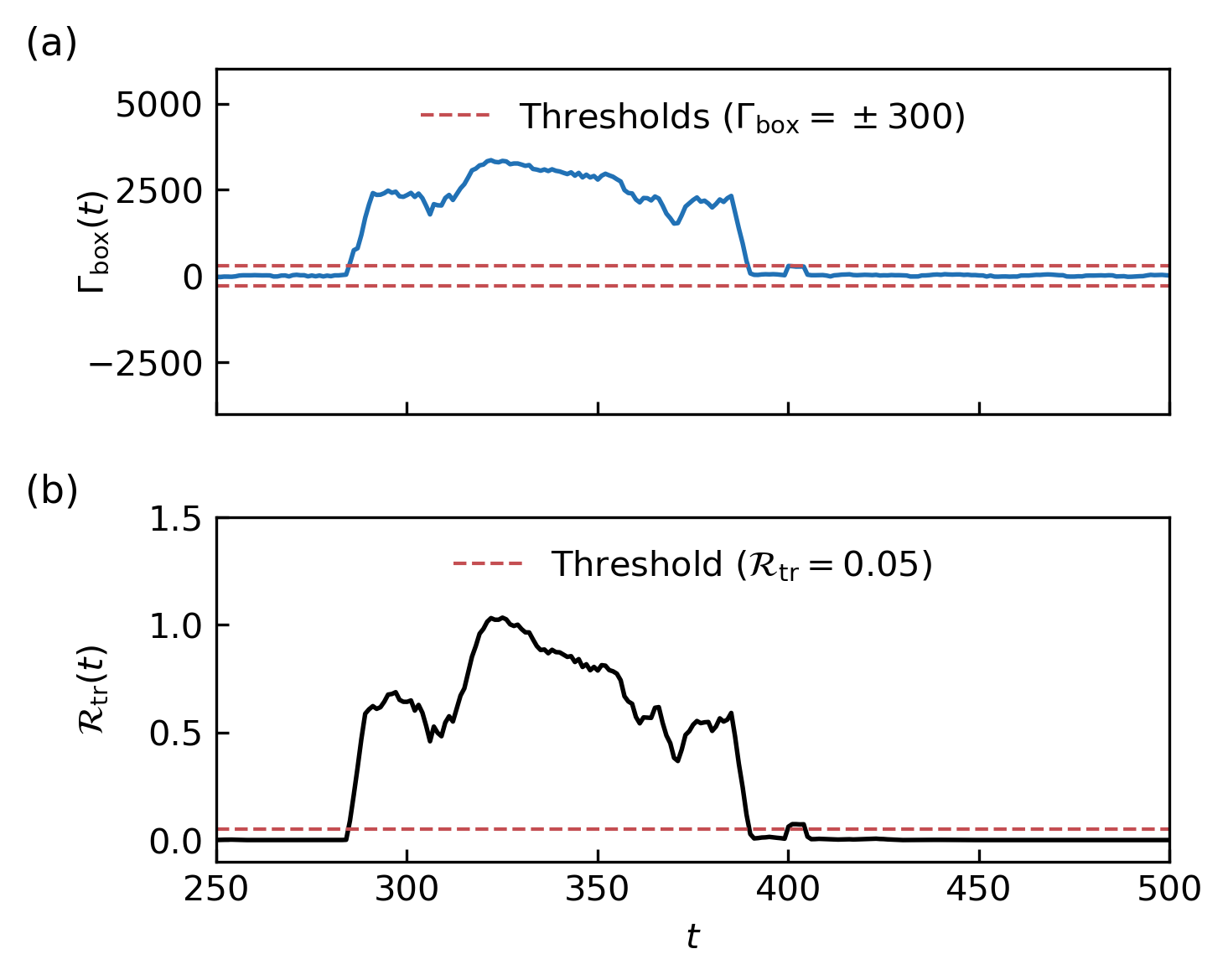}
    \caption{
    Representative time series of the window-averaged
    (a) box circulation $\Gamma_{\rm box}(t)$ and
    (b) per-particle transition rate $\mathcal R_{\rm tr}(t)$
    at $\rho=1.3$ and $\widetilde{\Delta}_{\mathrm{br}}=0$,
    shown over $t/\tau_{\mathrm B}\in[250,500]$.
    Each trailing averaging window spans $5\,\tau_{\mathrm B}$,
    and successive samples are evaluated every $1\,\tau_{\mathrm B}$.
    Dashed lines mark the classification thresholds
    $\Gamma_{\rm box}=\pm300\,\tau_{\mathrm B}^{-1}$ and
    $\mathcal R_{\rm tr}=5\times10^{-2}\,\tau_{\mathrm B}^{-1}$.
    }
    \label{fig:sm_nu_trans_time_switching}
\end{figure}

For the mirror-symmetric geometry $\widetilde{\Delta}_{\mathrm{br}}=0$, Fig.~\ref{fig:sm_nu_trans_time_switching} shows a representative trajectory that evolves from a jammed state to CCW circulation and subsequently returns to jamming, illustrating that switching can occur.

\begin{figure}[htb!]
    \centering
    \includegraphics[width=0.7\linewidth]{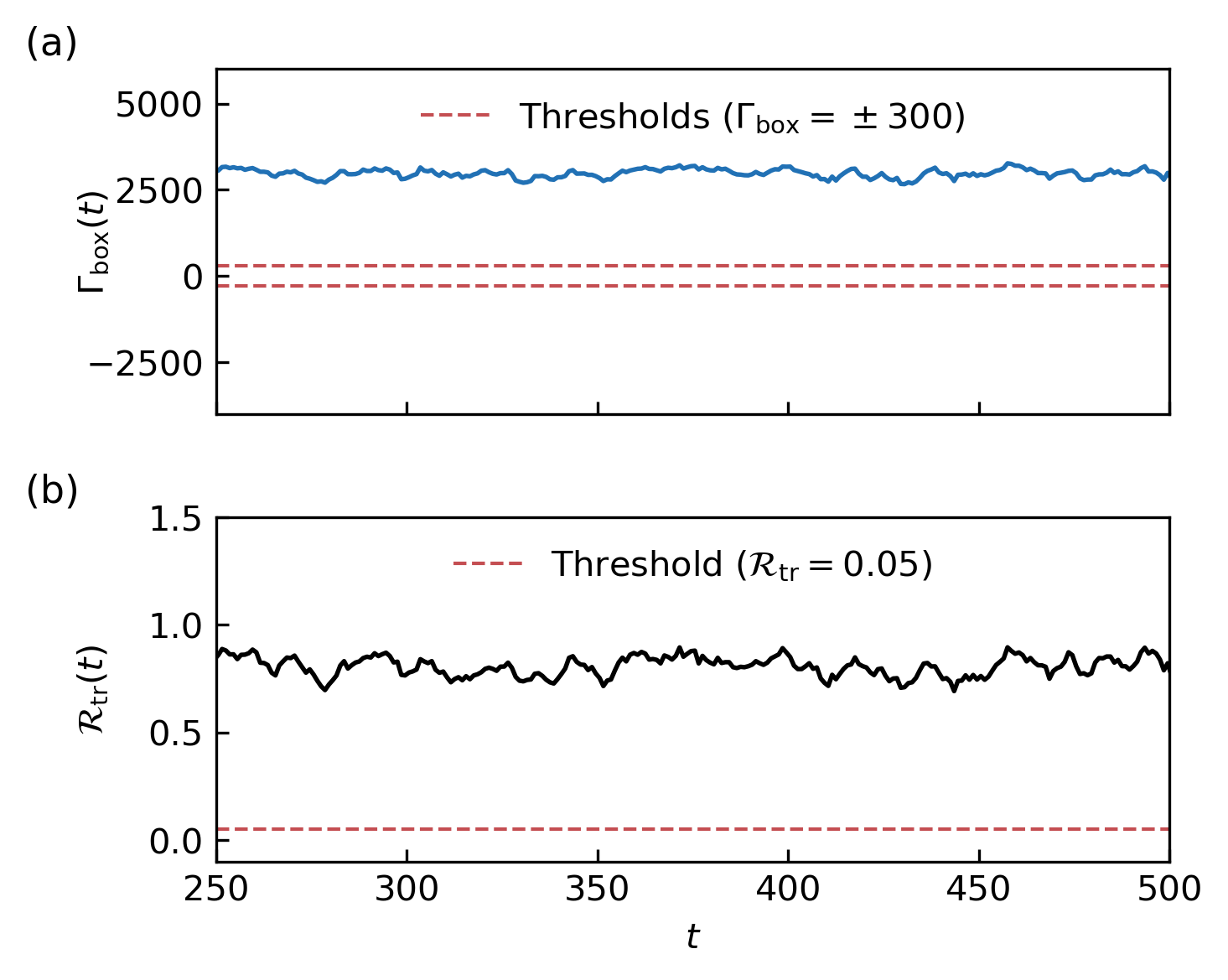}
    \caption{
    Representative time series of
    (a) $\Gamma_{\rm box}(t)$ and
    (b) $\mathcal R_{\rm tr}(t)$
    at $\rho=1.3$ and $\widetilde{\Delta}_{\mathrm{br}}=0.5$,
    shown over $t/\tau_{\mathrm B}\in[250,500]$.
    Averaging and classification thresholds are the same as in
    Fig.~\ref{fig:sm_nu_trans_time_switching}.
    }
    \label{fig:sm_nu_trans_time_switching_delta05}
\end{figure}

At $\widetilde{\Delta}_{\mathrm{br}}=0.5$, Fig.~\ref{fig:sm_nu_trans_time_switching_delta05} shows a contrasting example in which CCW circulation persists throughout the displayed interval. The sustained CCW circulation in this trajectory is consistent with the CCW bias observed in Fig.~\ref*{main:fig:geometry_dependence}(a) of the main text.

\begin{figure}[htb!]
    \centering
    \includegraphics[width=0.7\linewidth]{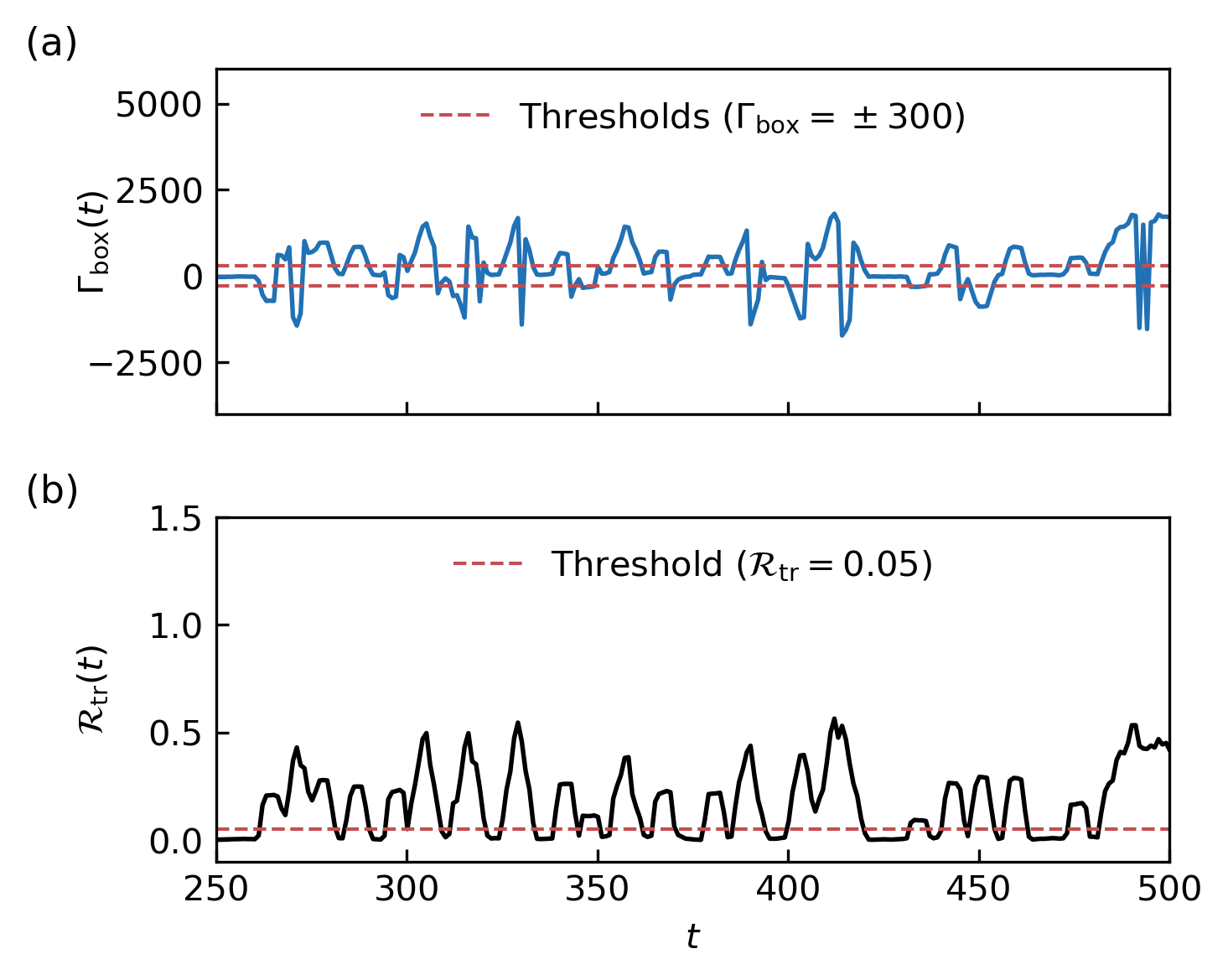}
    \caption{
    Representative time series of
    (a) $\Gamma_{\rm box}(t)$ and
    (b) $\mathcal R_{\rm tr}(t)$
    at $\rho=1.3$ and $\widetilde{\Delta}_{\mathrm{br}}=1$,
    shown over $t/\tau_{\mathrm B}\in[250,500]$.
    Averaging and classification thresholds are the same as in
    Fig.~\ref{fig:sm_nu_trans_time_switching}.
    }
    \label{fig:sm_nu_trans_time_switching_delta1}
\end{figure}

For the mirror-symmetric geometry $\widetilde{\Delta}_{\mathrm{br}}=1$, Fig.~\ref{fig:sm_nu_trans_time_switching_delta1} shows repeated switching among the threshold-defined jammed, CW, and CCW states.

Together, these representative trajectories show that the collective states can remain persistent over extended times, while transitions between jammed and circulating states, as well as between the two circulation directions, remain possible.

\supsection{Low-density continuum kinetic model}
\label{sec:sm_pde}

We introduce a continuum kinetic model to describe the low-density transport
regime and to provide an effective-medium comparison with the particle
simulations. The explicit particle--particle interactions are replaced by a
density-dependent effective propulsion speed, while translational and
rotational diffusion, relaxation toward the marker-dependent target
directions, and marker switching upon entry into the target regions are
retained. The effective speed is assumed to depend only on the total local
density, so that the leading effect of crowding is represented by a local
reduction of particle mobility. The confining walls are represented by
no-flux boundary conditions rather than by the explicit WCA wall potential
used in the particle simulations.

The model is intended as a low-density effective description. At higher
densities, effects not captured by the local effective-speed approximation,
including possible demixing, caging, and collective flow organization, may
become important. Accordingly, the model is not expected to reproduce the
high-density jammed or spontaneously circulating states observed in the
particle simulations.

\supsubsection{Distribution functions and Fokker--Planck equation}
\label{sec:sm_pde_distribution_fokker_planck}

The continuum results shown by the red dashed curve in Fig.~\ref*{main:fig:gamma-r_tr-fraction-fig2}(b) are obtained
from this low-density kinetic model. The basic fields are the
marker-resolved orientational densities
\begin{equation}
f_{\mathrm b}(\bm r,\theta,t),
\qquad
f_{\mathrm r}(\bm r,\theta,t),
\label{eq:sm_pde_distribution_fields}
\end{equation}
where $\bm r=(x,y)$ and $\theta$ is the particle orientation. The
corresponding marker-resolved number densities are
\begin{equation}
\rho_s(\bm r,t)
=
\int_0^{2\pi}
f_s(\bm r,\theta,t)\,\mathrm d\theta,
\qquad
s\in\{\mathrm b,\mathrm r\},
\label{eq:sm_state_density}
\end{equation}
and the total local density is
\begin{equation}
\rho(\bm r,t)
=
\rho_{\mathrm b}(\bm r,t)+\rho_{\mathrm r}(\bm r,t)
=
\int_0^{2\pi}
\left[
f_{\mathrm b}(\bm r,\theta,t)
+
f_{\mathrm r}(\bm r,\theta,t)
\right]\mathrm d\theta .
\label{eq:sm_pde_density}
\end{equation}
To distinguish the local density $\rho(\bm r,t)$ from the imposed mean
number density, we denote the latter by
$\rho_0=N/(L_xL_y)$ throughout this section.

The target-direction fields $\beta_{\mathrm b}(\bm r)$ and
$\beta_{\mathrm r}(\bm r)$ are those defined in
Sec.~\ref{sec:sm_model_wave}. They specify the preferred orientation
associated with each marker, while the instantaneous propulsion direction is
$\bm n(\theta)=(\cos\theta,\sin\theta)$. For
$s\in\{\mathrm b,\mathrm r\}$, the orientational density obeys
\begin{equation}
\partial_t f_s
=
-\nabla\cdot\left[v(\rho)\bm n(\theta)f_s-D_{\mathrm t}\nabla f_s\right]
-\partial_\theta\left[J\sin\!\left(\beta_s(\bm r)-\theta\right)f_s-D_{\mathrm r}\partial_\theta f_s\right].
\label{eq:sm_fp_angle}
\end{equation}
The first term describes effective self-propulsion and translational
diffusion, while the second describes relaxation toward the
marker-dependent target direction together with rotational diffusion.

\supsubsection{Effective-speed closure from a homogeneous reference system}
\label{sec:sm_pde_speed_closure}

To determine the density-dependent effective speed independently of the
channel geometry, we perform a separate set of homogeneous particle
simulations in a square domain with $L_x=L_y=30$ and periodic boundaries in
both spatial directions. The system contains no walls or target regions and
is therefore spatially homogeneous. Equal numbers of particles are assigned
markers $\mathrm b$ and $\mathrm r$, which remain fixed because no target
regions are present.

The reference system retains the same particle--particle interactions and
active-particle parameters as the channel simulations while removing the
spatial inhomogeneity associated with the target geometry and confining
walls. The measured mean particle speed therefore characterizes the
crowding-induced reduction of particle mobility. In the low-density regime,
the speed decreases approximately linearly with the uniform density
$\rho_0$. A linear fit over $\rho_0\leq0.5$ gives
\begin{equation}
v_{\rm ref}(\rho_0)=100-54\rho_0 .
\label{eq:sm_effective_speed_reference}
\end{equation}

The continuum model adopts a local-density approximation by applying this
homogeneous speed--density relation locally within the inhomogeneous channel,
\begin{equation}
v\!\left[\rho(\bm r,t)\right]
=
v_{\rm ref}\!\left[\rho(\bm r,t)\right]
=
100-54\rho(\bm r,t).
\label{eq:sm_effective_speed}
\end{equation}
Thus, the leading low-density effect of the microscopic particle
interactions is incorporated through the reduction of the local effective
speed. This approximation assumes that the local mobility is determined
primarily by the total density and neglects its possible dependence on the
local marker composition and spatial correlations.

\begin{figure}[t]
    \centering
    \includegraphics[width=0.58\linewidth]{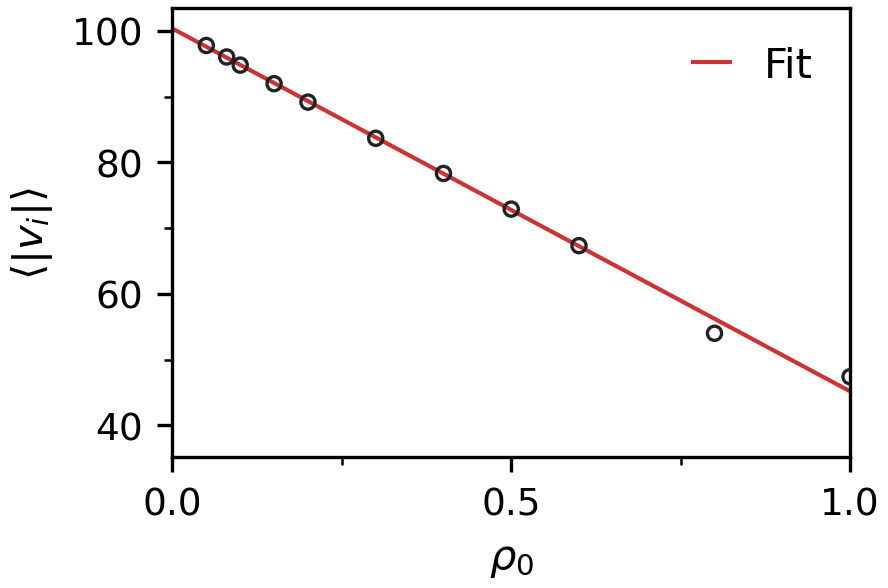}
    \caption{
    Mean particle speed as a function of the mean density $\rho_0$ in the
    homogeneous periodic reference system with $L_x=L_y=30$.
    The system is periodic in both spatial directions and contains no walls
    or target regions. Equal numbers of particles carry markers
    $\mathrm b$ and $\mathrm r$.
    The red dashed line shows the linear fit
    $v_{\rm ref}(\rho_0)=100-54\rho_0$ over $\rho_0\leq0.5$, which is used
    to define the local effective-speed closure in the continuum model.
    }
    \label{fig:sm_period_speed_fit}
\end{figure}

\supsubsection{Numerical implementation and transition-rate evaluation}
\label{sec:sm_pde_numerical_implementation}

The continuum equation is solved for the reference channel with
$L_x=L_y=30$ over
$-L_x/2\leq x<L_x/2$ and
$-y_{\rm PDE}\leq y\leq y_{\rm PDE}$, where
\[
y_{\rm PDE}
=
L_y/2-2^{1/6}\sigma/2
\simeq14.44.
\]
This corresponds to the position at which the WCA wall force used in the
particle simulations vanishes. Unless stated otherwise, the continuum
calculations use $D_{\mathrm t}=1$, $D_{\mathrm r}=3$, and $J=10$, together
with the same target-region geometry and target-direction fields as in the
corresponding particle simulations.

Periodic boundary conditions are imposed along $x$ and in the orientation
coordinate $\theta$. At the upper and lower boundaries,
$y=\pm y_{\rm PDE}$, the normal particle flux vanishes,
\begin{equation}
\left[
v(\rho)\sin\theta\,f_s
-
D_{\mathrm t}\partial_y f_s
\right]_{y=\pm y_{\rm PDE}}
=0,
\qquad
s\in\{\mathrm b,\mathrm r\}.
\label{eq:sm_pde_noflux_y}
\end{equation}
Thus, no probability flux crosses the upper or lower boundaries.

The initial condition follows that of the particle simulations.
The total density is spatially uniform,
$\rho(\bm r,0)=\rho_0$, and the orientations are uniformly distributed over
$\theta\in[0,2\pi)$. In the neutral region, the two markers are populated
equally, whereas particles in the light-blue and light-red target regions
are assigned markers $\mathrm b$ and $\mathrm r$, respectively.

Each numerical time step consists of two operations. First, the two
marker-resolved distributions are evolved according to
Eq.~\eqref{eq:sm_fp_angle}, using the local effective speed defined in
Eq.~\eqref{eq:sm_effective_speed}. The cyclic retargeting rule is then
applied through an instantaneous local projection. Let $t^-$ and $t^+$
denote the distributions immediately before and after this projection,
respectively. In the light-blue target region
$\mathcal R_{\mathrm b}$,
\begin{equation}
f_{\mathrm b}(\bm r,\theta,t^+)
=
f_{\mathrm b}(\bm r,\theta,t^-)
+
f_{\mathrm r}(\bm r,\theta,t^-),
\qquad
f_{\mathrm r}(\bm r,\theta,t^+)=0,
\qquad
\bm r\in\mathcal R_{\mathrm b},
\label{eq:sm_instant_blue}
\end{equation}
whereas in the light-red target region
$\mathcal R_{\mathrm r}$,
\begin{equation}
f_{\mathrm r}(\bm r,\theta,t^+)
=
f_{\mathrm b}(\bm r,\theta,t^-)
+
f_{\mathrm r}(\bm r,\theta,t^-),
\qquad
f_{\mathrm b}(\bm r,\theta,t^+)=0,
\qquad
\bm r\in\mathcal R_{\mathrm r}.
\label{eq:sm_instant_red}
\end{equation}
In the neutral region $\mathcal R_{\mathrm n}$, the two distributions are
unchanged by the projection. This operation conserves the total density
$\rho=\rho_{\mathrm b}+\rho_{\mathrm r}$ while updating the local marker
composition.

The same projection step determines the number of marker-switching events
during each numerical time step,
\begin{equation}
\Delta N_{\mathrm{trans}}
=
\int_{\mathcal R_{\mathrm b}}\mathrm d\bm r\int_0^{2\pi}\mathrm d\theta\,
f_{\mathrm r}(\bm r,\theta,t^-)
+
\int_{\mathcal R_{\mathrm r}}\mathrm d\bm r\int_0^{2\pi}\mathrm d\theta\,
f_{\mathrm b}(\bm r,\theta,t^-).
\label{eq:sm_pde_switched_mass}
\end{equation}
The corresponding per-particle transition rate is
\begin{equation}
\mathcal R_{\rm tr}
=
\frac{\Delta N_{\mathrm{trans}}}{N\Delta t},
\qquad
N=\rho_0L_xL_y,
\label{eq:sm_pde_nu_trans}
\end{equation}
where $\Delta t$ is the numerical time step.

The evolution and projection steps are repeated until a stationary solution
is reached. The continuum density distributions and transition rates
reported below are evaluated from this stationary solution. At each sampled mean density $\rho_0$, the stationary continuum solution is used to evaluate the corresponding transition rate $\mathcal R_{\rm tr}$. The resulting values are connected by the red dashed curve in Fig.~\ref*{main:fig:gamma-r_tr-fraction-fig2}(b) of the main text as a guide to the eye.

\supsubsection{Comparison with particle simulations}
\label{sec:sm_pde_md_comparison}

We compare the stationary continuum solution with overdamped Brownian dynamics simulations in the low-density regime, using the symmetric geometry with
$\rho_0=0.1$, $\widetilde{\Delta}_{\mathrm{br}}=0$,
$F_0=100$, and $J=10$.

\begin{figure}[htbp]
    \centering
    \includegraphics[width=0.8\linewidth]{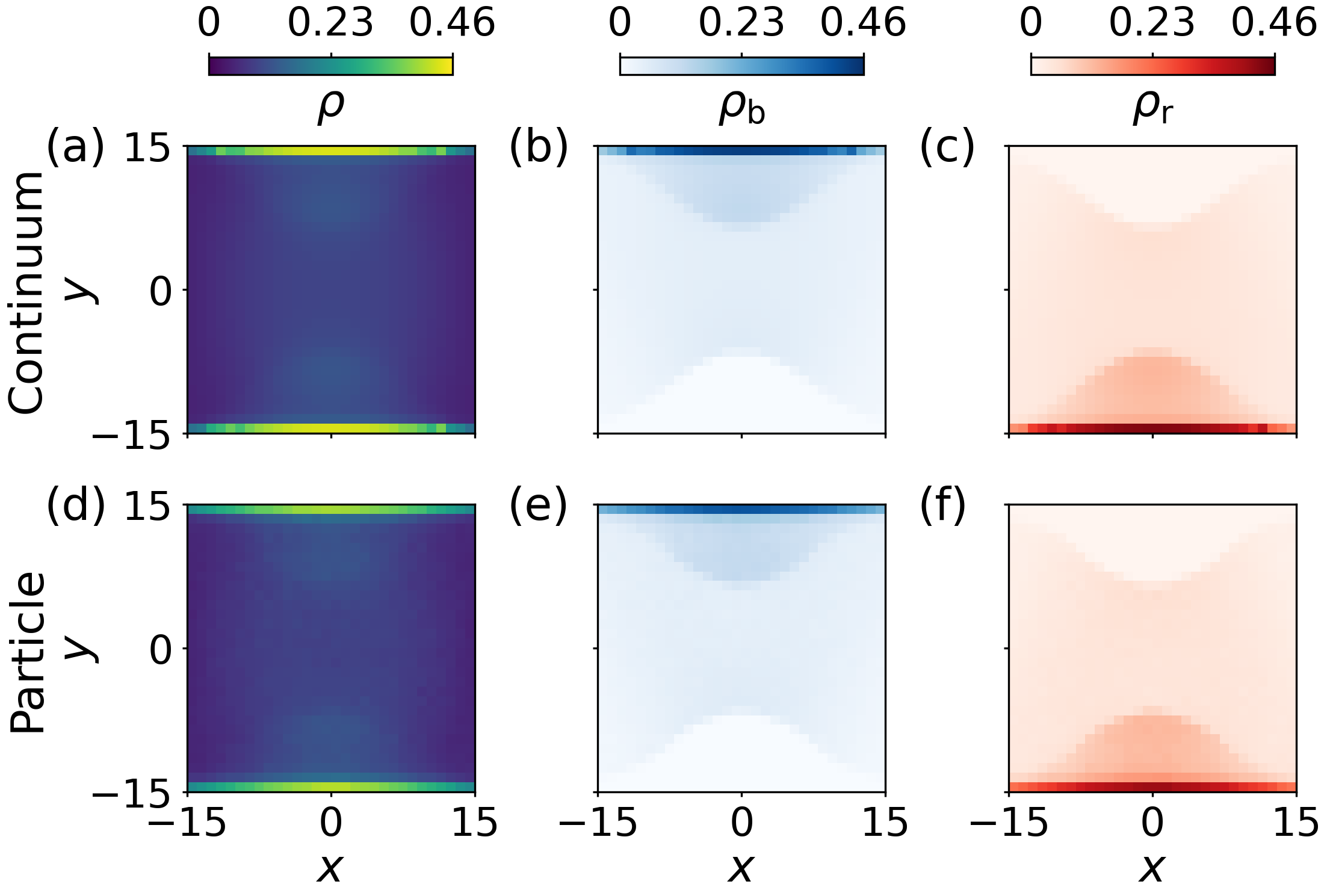}
    \caption{
    Comparison of stationary density fields from the continuum model and particle simulations for $\rho_0=0.1$, $\widetilde{\Delta}_{\mathrm{br}}=0$, $F_0=100$, and $J=10$.
(a--c) Continuum results for the total density $\rho$, marker-$\mathrm b$ density $\rho_{\mathrm b}$, and marker-$\mathrm r$ density $\rho_{\mathrm r}$, respectively.
(d--f) Corresponding results from overdamped Brownian dynamics simulations.
    }
    \label{fig:sm_md_pde_rho0p1_delta0_density}
\end{figure}

\begin{figure}[htbp]
    \centering
    \includegraphics[width=0.5\linewidth]{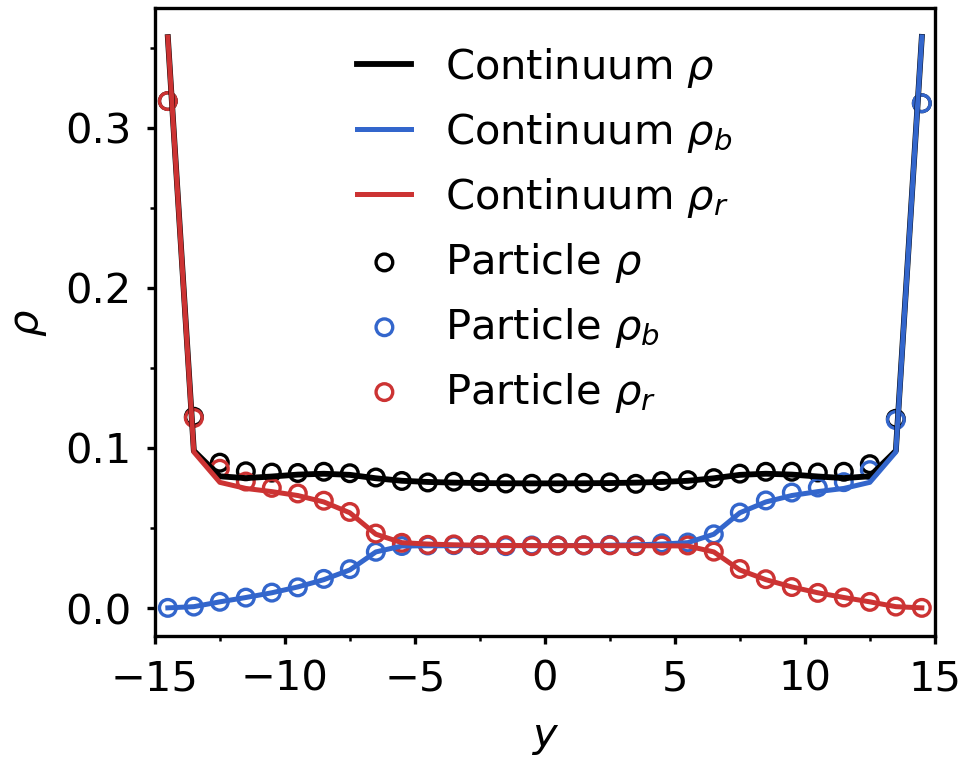}
    \caption{
   Transverse density profiles for the same parameters as in
Fig.~\ref{fig:sm_md_pde_rho0p1_delta0_density}.
The total density $\rho$, marker-$\mathrm b$ density
$\rho_{\mathrm b}$, and marker-$\mathrm r$ density
$\rho_{\mathrm r}$ are averaged along $x$ and over unit-width intervals
in $y$. The same coarse-graining procedure is applied to the continuum
and particle results. Solid curves show the stationary continuum solutions,
and open circles show the corresponding results from overdamped Brownian
dynamics simulations.
    }
    \label{fig:sm_md_pde_rho0p1_delta0_rhoy}
\end{figure}

Figure~\ref{fig:sm_md_pde_rho0p1_delta0_density} compares the stationary
two-dimensional density fields from the two descriptions.
The continuum model reproduces the overall spatial redistribution of the
total and marker-resolved densities observed in the particle simulations,
including the symmetry of the
$\widetilde{\Delta}_{\mathrm{br}}=0$ geometry and the accumulation
associated with the two target regions.

We further compare the corresponding transverse density profiles.
As shown in Fig.~\ref{fig:sm_md_pde_rho0p1_delta0_rhoy}, the continuum
solution reproduces the total, marker-$\mathrm b$, and marker-$\mathrm r$
profiles from the particle simulations with good agreement in both their
overall shapes and spatial variations across the channel.
No parameters are fitted to the density profiles in
Figs.~\ref{fig:sm_md_pde_rho0p1_delta0_density} and
\ref{fig:sm_md_pde_rho0p1_delta0_rhoy}; the density-dependent effective
speed is determined independently from the homogeneous periodic reference
system described above.

\supsection{Annular circulation and geometric robustness}
\label{sec:sm_annulus_more_data}

The annular geometry introduced in Fig.~\ref*{main:fig:annulus_unidirectional} of the main text provides a reduced setting for examining spontaneous circulation. By fixing the vortex core at the center of the annulus, it isolates the cyclic counterflow along the azimuthal direction while retaining the same particle dynamics, cyclic marker switching, and crowding effects. Here we provide two additional results: a representative low-density noncirculating state and a systematic test of the robustness of the density-dependent circulation against variations in the annular geometry.

\begin{figure}[H]
    \centering
    \includegraphics[width=0.8\linewidth]
    {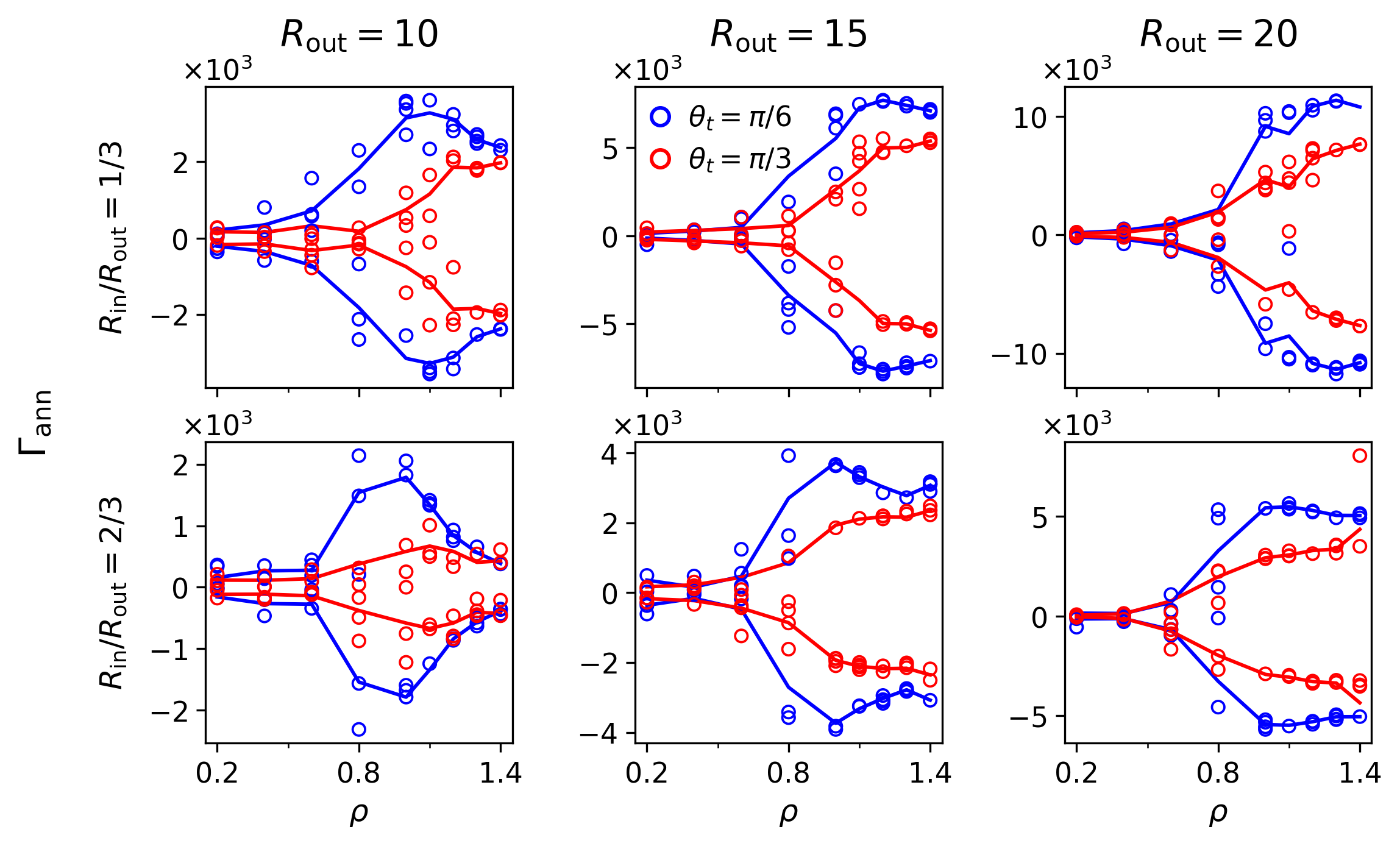}
    \caption{
Annular circulation $\Gamma_{\rm ann}$ as a function of density for different annular geometries. The two rows correspond to $R_{\rm in}/R_{\rm out}=1/3$ and $2/3$, and the three columns to $R_{\rm out}=10$, $15$, and $20$. The two colors correspond to target-sector widths $\theta_{\rm t}=\pi/6$ and $\pi/3$. Open circles show the last valid $5\,\tau_{\mathrm B}$ trailing-window value from each of five independent realizations at every parameter point. Solid curves show $\pm\langle|\Gamma_{\rm ann}|\rangle$, obtained by averaging the absolute values over the five realizations at each parameter point.
}
\label{fig:sm_annulus_geometric_robustness}
\end{figure}

At low density, the annular system remains in a noncirculating transport state. Movie~S5 shows a representative trajectory at $\rho=0.3$, $R_{\rm in}=10$, $R_{\rm out}=15$, and $\theta_{\rm t}=\pi/3$. Particles continue to move between the two target sectors and undergo cyclic marker switching, but their motion does not organize into a persistent global circulation. Instead, CW and CCW motion coexist and compete, leaving the net annular circulation close to zero. This behavior is consistent with the low-density regime in Fig.~\ref*{main:fig:annulus_unidirectional} of the main text and shows that annular confinement alone does not select a circulation direction.

We next test the robustness of the density-dependent circulation against variations in the annular geometry. Starting from the setup used in Fig.~\ref*{main:fig:annulus_unidirectional}(c) of the main text, we vary the target-sector width $\theta_{\rm t}$, the outer radius $R_{\rm out}$, and the ratio $R_{\rm in}/R_{\rm out}$. Specifically, we consider $\theta_{\rm t}=\pi/6$ and $\pi/3$, $R_{\rm out}=10$, $15$, and $20$, and $R_{\rm in}/R_{\rm out}=1/3$ and $2/3$, while keeping the remaining dynamical parameters and simulation procedures unchanged.

Figure~\ref{fig:sm_annulus_geometric_robustness} shows $\Gamma_{\rm ann}$ as a function of density for these geometries. At low density, $\Gamma_{\rm ann}$ remains close to zero in all cases, consistent with the noncirculating dynamics illustrated in Movie~S5. With increasing density, the measurements develop positive and negative branches corresponding to spontaneously selected CCW and CW circulation, respectively. Changes in $\theta_{\rm t}$, $R_{\rm out}$, and $R_{\rm in}/R_{\rm out}$ affect the quantitative density dependence of $\Gamma_{\rm ann}$, but the emergence of spontaneous macroscopic circulation at higher density persists across all geometries considered. These results show that the density-dependent circulation is robust to substantial variations in the annular geometry and is not specific to the particular dimensions used in Fig.~\ref*{main:fig:annulus_unidirectional}.

\supsection{Low-density current bias in the offset geometry}
\label{sec:sm_offset_density_circulation}

As shown in the main text, a finite relative interface offset breaks the
mirror symmetry of the channel and biases the circulation direction selected
at higher density. In particular,
$\widetilde{\Delta}_{\mathrm{br}}=0.5$ preferentially selects
counterclockwise (CCW) circulation. Here we examine how this geometric
asymmetry is already reflected in the particle-current distribution in the
low-density, noncirculating regime. This analysis provides a simple
low-density signature of the directional bias, without assuming that the
same current organization directly determines the high-density circulating
state.

The box circulation can be decomposed into contributions from particles
with the two internal markers,
\begin{equation}
\Gamma_{\mathcal B}
=
\Gamma_{\mathcal B,\mathrm b}
+
\Gamma_{\mathcal B,\mathrm r},
\qquad
\Gamma_{\mathcal B,s}
=
\oint_{\partial\mathcal B}
\bm j_s\cdot\mathrm d\bm\ell,
\quad
s\in\{\mathrm b,\mathrm r\},
\label{eq:sm_marker_circulation}
\end{equation}
where both contributions are evaluated along the same
counterclockwise-oriented contour.

\begin{figure}[htbp]
    \centering
    \includegraphics[width=0.65\linewidth]{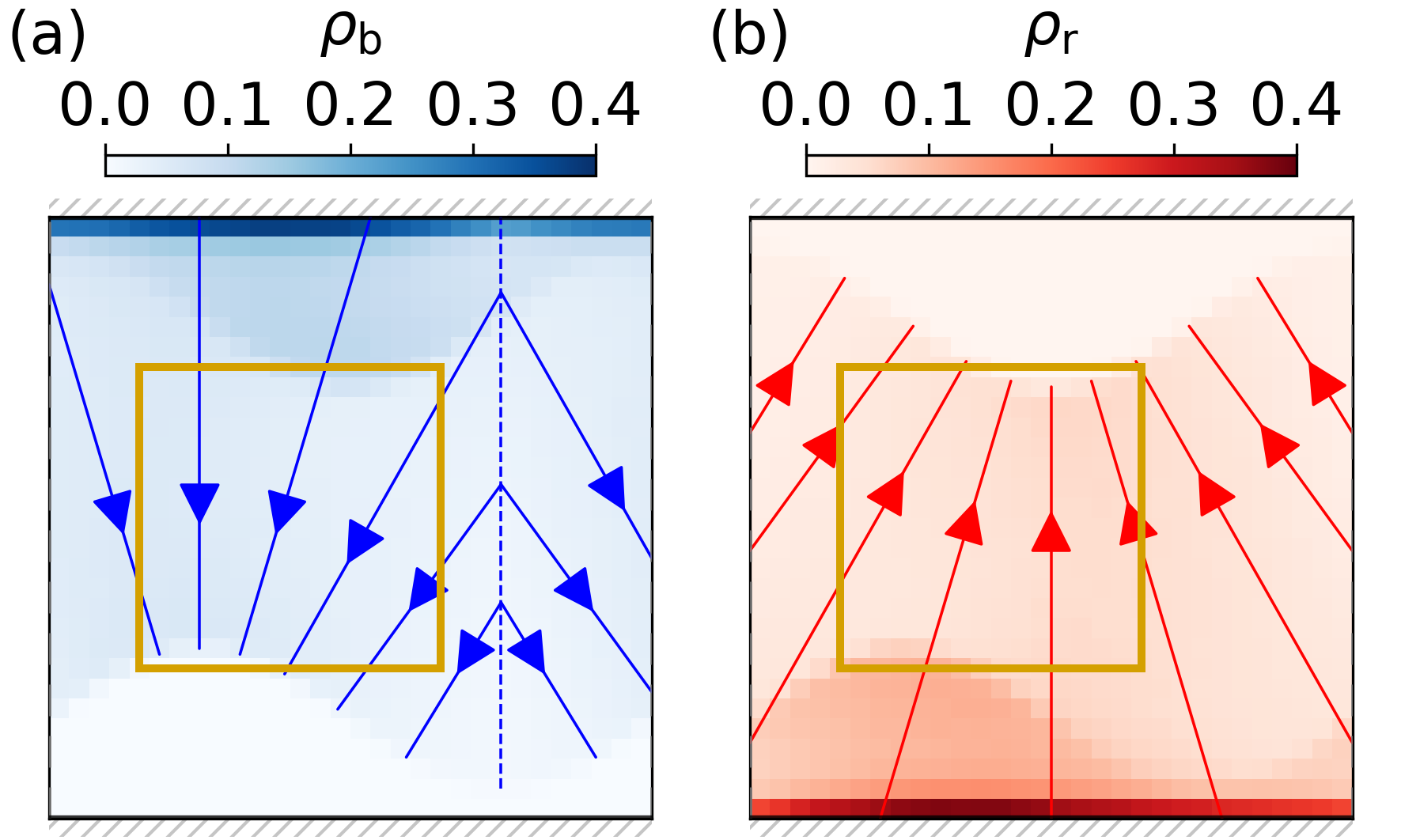}
    \caption{
    Particle-simulation density distributions and target-direction fields at
    $\rho=0.1$ and $\widetilde{\Delta}_{\mathrm{br}}=0.5$.
    (a) Density distribution $\rho_{\mathrm b}$ and target-direction field
    $\beta_{\mathrm b}(\bm r)$ for particles with marker $\mathrm b$.
    (b) Corresponding quantities $\rho_{\mathrm r}$ and
    $\beta_{\mathrm r}(\bm r)$ for particles with marker $\mathrm r$.
    Arrows indicate the local target directions.
    The yellow outlines mark the same $15\sigma\times15\sigma$ box
    $\mathcal B^*$, selected by maximizing the absolute circulation of the
    mean total particle current.
    }
    \label{fig:sm_offset_density_beta}
\end{figure}

Figure~\ref{fig:sm_offset_density_beta} shows the marker-resolved density
distributions and target-direction fields for
$\rho=0.1$ and $\widetilde{\Delta}_{\mathrm{br}}=0.5$.
Applying the same box-selection procedure used to define
$\Gamma_{\rm box}$ identifies a box $\mathcal B^*$ on the left side of
the channel with the largest circulation magnitude, giving
\[
\Gamma_{\rm box}
=
\Gamma_{\mathcal B^*}
\simeq
+87.62\,\tau_{\mathrm B}^{-1}.
\]
Near the upper edge of this box, particles with marker $\mathrm b$
accumulate in a region where $\beta_{\mathrm b}$ has a predominantly
leftward component, whereas near the lower edge, particles with marker
$\mathrm r$ accumulate where $\beta_{\mathrm r}$ has a predominantly
rightward component. Along the counterclockwise-oriented boundary of
$\mathcal B^*$, both contributions therefore favor a positive tangential
particle current.

Thus, even in the low-density noncirculating regime, the offset geometry
produces an asymmetric current distribution with a positive local
circulation bias. The sign of this bias is consistent with the preferential
selection of CCW circulation observed at higher density in the main text.
We emphasize, however, that this low-density current pattern is not intended
as a complete mechanism for the high-density circulating state, where
particle interactions and collective organization may further modify the
current distribution.

\supsection{Multiple vortices in an enlarged channel}
\label{sec:sm_system_size_multiple_vortices}

The main text focuses on the reference channel with $L_x=L_y=30$, where the
circulating state typically organizes into a single vortex. To examine how
this organization changes in a larger system, we increase the channel length
along the periodic $x$ direction while keeping the transverse size
unchanged.

\begin{figure}[H]
    \centering
    \includegraphics[width=0.6\linewidth]{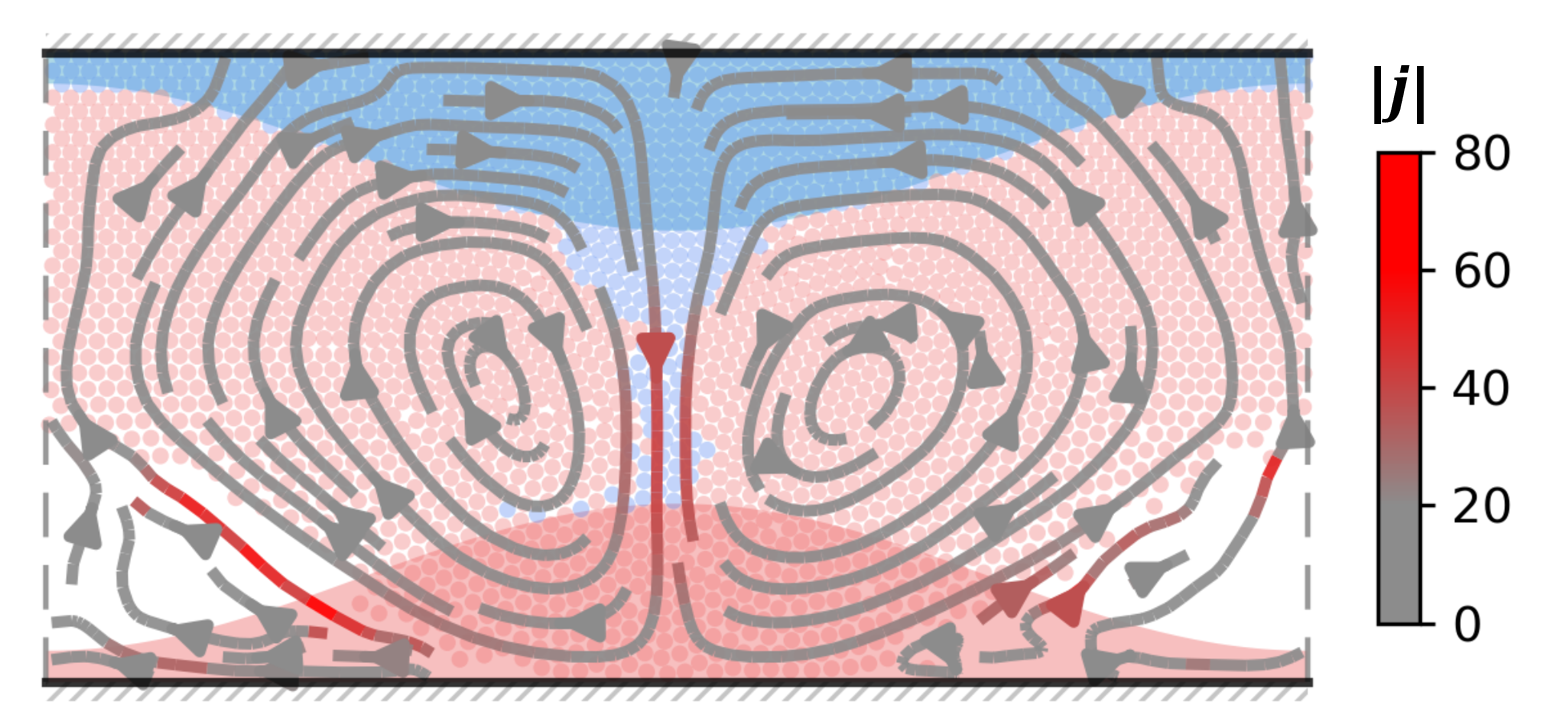}
    \caption{
    Particle-current field overlaid on a particle snapshot for an enlarged
    channel with $L_x=60$, $L_y=30$, $h_0=5$,
    $h_{\mathrm m}=3.5$, and $\rho=1.4$.
    Two spatially separated vortices coexist in the enlarged channel.
    In this realization, their circulation directions remain correlated.
    Particle colors follow the same convention as in the main text.
    The streamlines represent the coarse-grained particle-current field
    $\bm j$, and the color bar indicates its magnitude.
    The corresponding dynamics are shown in Movie~S6.
    }
    \label{fig:sm_large_system_multiple_vortices}
\end{figure}

Figure~\ref{fig:sm_large_system_multiple_vortices} shows a representative
example for $L_x=60$ and $L_y=30$ at $\rho=1.4$. Two spatially separated
vortices coexist in the enlarged channel, showing that the single-vortex
circulation observed in the reference system can give way to a
multiple-vortex configuration when additional space is available along the
channel. In this realization, the circulation directions of the two vortices
remain correlated rather than being selected independently. The
corresponding dynamics are shown in Movie~S6. All other interaction,
driving, interface, and dynamical parameters are the same as those used for
the reference channel in Fig.~\ref*{main:fig:model_overview}(f) of the main text.

\supsection{Movie captions}
\label{sec:sm_movies}

The movies cited in the main text and Supplemental Material are described
below. Unless stated otherwise, the simulations use the same microscopic
parameters as in the main text:
$D_{\mathrm t}=1$, $D_{\mathrm r}=3$, $\mathrm{Pe}=100$, and $J=10$,
with $\sigma=k_{\mathrm B}T=\gamma=1$.
Particle colors indicate their instantaneous internal markers. 
In each movie, six representative particles are highlighted for visual tracking. The center of each highlighted particle is assigned a distinct fixed color that remains unchanged over time, while its outer rim retains the marker-dependent color and therefore switches between red and blue as the particle retargets. The fixed center colors are used solely to facilitate tracking and carry no additional physical meaning.

\begin{itemize}

\item Movie S1:
This movie corresponds to the low-density state shown in Fig.~\ref*{main:fig:model_overview}(d) of the
main text. The channel has $L_x=L_y=30$, $h_0=5$,
$h_{\mathrm m}=3.5$, $\widetilde{\Delta}_{\mathrm{br}}=0$, and
$\rho=0.2$. Particles continuously undergo cyclic retargeting between the
two target regions, while interparticle collisions remain infrequent and no
persistent collective circulation develops. The movie illustrates the
target-directed noncirculating transport characteristic of the dilute regime.

\item Movie S2:
This movie corresponds to the jammed state shown in Fig.~\ref*{main:fig:model_overview}(e) of the main
text. The channel has $L_x=L_y=30$, $h_0=5$,
$h_{\mathrm m}=3.5$, $\widetilde{\Delta}_{\mathrm{br}}=0$, and
$\rho=1.30$. Particles carrying the two markers accumulate predominantly on
opposite sides of the channel, where the counterpropagating flows obstruct
one another. Transport between the two target regions is consequently
strongly suppressed, producing a long-lived jammed state with weak particle
current.

\item Movie S3:
This movie corresponds to the circulating state shown in Fig.~\ref*{main:fig:model_overview}(f) of the
main text, under the same control parameters as Movie~S2:
$L_x=L_y=30$, $h_0=5$, $h_{\mathrm m}=3.5$,
$\widetilde{\Delta}_{\mathrm{br}}=0$, and $\rho=1.30$.
In contrast to the jammed realization, the particles organize into a
persistent macroscopic vortex and maintain cyclic transport between the two
target regions. The movie illustrates the coherent circulating state
observed under the same control parameters as the jammed state.

\item Movie S4:
This movie illustrates the spontaneous symmetry-breaking dynamics associated
with Fig.~\ref*{main:fig:annulus_unidirectional} of the main text. The annular geometry has
$R_{\rm in}=10$, $R_{\rm out}=15$, $\theta_{\rm t}=\pi/3$, and
$\rho=1.4$. Starting from a crowded configuration with approximately
balanced CW and CCW motion, a fluctuation generates an initial directional
imbalance. Subsequent particle redirection under crowding amplifies this
imbalance, eventually producing persistent macroscopic circulation. The
movie illustrates the fluctuation-amplification process associated with
spontaneous selection of the circulation handedness.

\item Movie S5:
This movie accompanies Sec.~\ref{sec:sm_annulus_more_data} and shows the
low-density annular dynamics for
$\rho=0.3$, $R_{\rm in}=10$, $R_{\rm out}=15$, and
$\theta_{\rm t}=\pi/3$. Particles undergo cyclic transport between the two
target sectors, while CW and CCW motion coexist without developing a
persistent global circulation.

\item Movie S6:
This movie accompanies
Sec.~\ref{sec:sm_system_size_multiple_vortices}.
The enlarged channel has $L_x=60$, $L_y=30$, $h_0=5$,
$h_{\mathrm m}=3.5$, $\widetilde{\Delta}_{\mathrm{br}}=0$, and
$\rho=1.4$, with all other parameters unchanged from the reference channel.
Two spatially separated rotating regions persist in the enlarged system,
illustrating the multiple-vortex dynamics described in
Sec.~\ref{sec:sm_system_size_multiple_vortices}.

\end{itemize}

\ifrevtex
  \bibliographystyle{refs/apsrev4-2-titles}
\else
  \bibliographystyle{unsrt}
\fi
\bibliography{refs/merge}